\documentclass[11pt,a4paper]{article}

\usepackage[T1]{fontenc}
\usepackage[utf8]{inputenc}
\usepackage{lmodern}
\usepackage[a4paper,margin=2.5cm]{geometry}
\usepackage{microtype}
\usepackage{amsmath,amssymb}
\usepackage{graphicx}
\usepackage{booktabs,array,tabularx}
\usepackage{float}
\usepackage[font=footnotesize,labelfont=bf]{caption}
\usepackage[numbers,sort&compress]{natbib}
\usepackage[hidelinks]{hyperref}

\hypersetup{
  pdftitle={Engineered Physical Memory in Quantum Neuromorphic Hardware: Photonic Quantum Memristors, Non-Markovian Dynamics and an Environmental Time-Series Benchmark},
  pdfauthor={Domenica Dibenedetto}
}

\newcommand{\doilink}[2]{doi:\href{https://doi.org/#1}{#2}}
\ExplSyntaxOn
\tl_new:N \l_qnova_doi_tl
\NewDocumentCommand{\doi}{m}
  {
    \tl_set:Nx \l_qnova_doi_tl { \tl_to_str:n {#1} }
    \tl_replace_all:Nnn \l_qnova_doi_tl { / } { / \penalty 700 \scan_stop: }
    \doilink {#1} { \l_qnova_doi_tl }
  }
\ExplSyntaxOff

\makeatletter
\renewcommand\paragraph{\@startsection{paragraph}{4}{\parindent}{0pt}{-1em}{\normalfont\normalsize\bfseries}}
\makeatother

\newcolumntype{L}[1]{>{\raggedright\arraybackslash\hspace{0pt}}p{#1}}
\newcolumntype{Y}{>{\raggedright\arraybackslash\hspace{0pt}}X}
\newcommand{\tablesetup}{\small\setlength{\tabcolsep}{4pt}\renewcommand{\arraystretch}{1.15}}

\newcommand{\dd}{\mathrm{d}}
\newcommand{\ket}[1]{|#1\rangle}
\newcommand{\bra}[1]{\langle#1|}
\newcommand{\us}{$\mu$s}
\DeclareMathOperator{\Tr}{Tr}

\usepackage{etoolbox}
\makeatletter
\patchcmd{\l@section}{1.0em}{1.5em}{}{}
\makeatother

\title{Engineered Physical Memory in\\
Quantum Neuromorphic Hardware:\\[2pt]
Photonic Quantum Memristors, Non-Markovian Dynamics\\
and an Environmental Time-Series Benchmark}

\author{Domenica Dibenedetto\thanks{Corresponding author.}\\[4pt]
Department of Advanced Computing Sciences, Maastricht University\\[2pt]
\texttt{domenica.dibenedetto@maastrichtuniversity.nl}\\[4pt]
Salahuddin Nur\\[4pt]
Department of Quantum and Computer Engineering, Delft University of Technology\\[2pt]
\texttt{s.nur@tudelft.nl}}

\date{}

\begin{document}

\maketitle

\begin{abstract}
Physical memory that is usually treated as an imperfection in quantum devices may be useful for temporal processing. We set out how to test this for quantum neuromorphic hardware built from photonic quantum memristors. In such devices memory can sit in a classical measurement record, in a retained optical mode coupled to a structured environment, or in both, and these carriers act on timescales that differ by many orders of magnitude. We review the relevant neuron models, open-system theory and photonic experiments, and propose a reference neuron model, a memristive optical mode coupled to a pseudomode, in which each memory mechanism has its own control. Its controls include a fixed-setting Markovian model with matched stationary coherent response and a classical coupled-mode model with the same auxiliary state. Together they support separate tests of three claims: that retained memory helps, that non-Markovian dynamics helps, and that the quantum implementation contributes. For each claim we specify the hardware route and the inputs and observables that can test it, including two-photon interference with joint-count features as the selected quantum control. We also define a retrospective benchmark on satellite active-fire detections with mechanism-matched classical baselines, and quantitative stage-gates. This roadmap reports no experimental results; it defines experiments designed to test these claims.

\par\vspace{6pt}{\rightskip=0pt plus 2em\relax\noindent\textbf{Keywords:} quantum neuromorphic computing; photonic quantum memristors; non-Markovian open quantum systems; reservoir computing; environmental time series\par}
\end{abstract}

\tableofcontents

\section{Introduction}
\label{sec:intro}

Rare-event detection, online adaptation and low-power inference at the edge require a processor to retain temporal context and to respond to non-stationary signals. In conventional architectures this context is held as stored state and moved between memory and processor, which costs energy and latency. Neuromorphic computing places memory in the physical substrate instead: spiking dynamics, adaptive conductances and recurrent loops perform part of the computation in the device itself~\cite{Markovic2020,Shastri2021}.

Quantum neuromorphic computing asks whether open quantum dynamics can play the same role~\cite{Markovic2020}. This reverses the usual stance of quantum information processing, which treats interaction with the environment as decoherence to be suppressed. Existing approaches include quantum reservoir computing, circuit-based quantum neurons, quantum spiking models and quantum memristive devices (Section~\ref{sec:qneuron}). Two gaps remain. Many of the models compared here do not represent memory-dependent conductance, adaptation or structured environmental feedback explicitly, and device demonstrations are not yet tied to a benchmark framework that separates a quantum-specific benefit from an increase in model complexity.

This roadmap sets out how to close these gaps for hardware built from photonic quantum memristors. Its thesis is that engineered physical memory can be a computational resource for temporal processing. In such devices the memory can sit in a classical measurement record (Route~A), in a retained optical mode coupled to a structured environment (Route~B), or in both. Route~B permits controlled exchange with an optical environment; a hidden classical record can also produce non-Markovian reduced dynamics. Whether retained optical memory adds anything to record feedback is the decisive question. The two routes act on very different timescales: the reference ring modes live for nanoseconds, whereas a controller record can be kept for as long as its storage permits. Which memory a task can use therefore depends on how fast its inputs arrive and how they are physically encoded (Section~\ref{sec:timescales}).

The framework links four levels: biophysical neuron models as sources of interpretable mechanisms~\cite{HodgkinHuxley1952}; open quantum systems as the language for distinguishing Markovian dissipation from non-Markovian memory~\cite{Breuer2016,BreuerPetruccione2007}; quantum memristors and neuromorphic photonics as device routes~\cite{Shastri2021,Pfeiffer2016,Sanz2018,Spagnolo2022}; and temporal and environmental benchmarks as the test. We focus on photonics because optical systems offer high bandwidth, multiplexing in time, frequency and space, and integration with sensing and communication~\cite{Shastri2021}, and because photonic quantum memristors have already been demonstrated~\cite{Spagnolo2022,Selimovic2026}. Superconducting circuits, trapped ions, neutral atoms, colour centres and spin systems offer other trade-offs.

We do not claim quantum advantage. A useful memory effect, a benefit from non-Markovian dynamics and a quantum-specific contribution are separate results, and each requires its own comparison (Table~\ref{tab:comparisons}): retained versus reset auxiliary modes; non-Markovian models versus fixed-setting Markovian controls with matched stationary coherent response; and quantum implementations versus classical controls with the same auxiliary state.

The paper makes four contributions. First, it links biophysical neuron dynamics to open quantum memory models and compares existing quantum neuron models. Second, it maps the memory carriers available in photonic quantum memristors onto their timescales and onto the tasks they can serve. Third, it proposes a reference neuron model with a separate control for each memory mechanism, together with the network, hardware and resource rules needed to test it. Fourth, it defines a retrospective benchmark on satellite active-fire detections with mechanism-matched classical baselines, and quantitative stage-gates.

These contributions address specific gaps in existing work. Conductance-based neuron models give interpretable dynamics but are rarely connected to a quantum implementation or a benchmark. The quantum neuron models compared here motivate more explicit tests of their memory mechanisms. The computational value of non-Markovian dynamics has been studied in qubit reservoirs~\cite{Sannia2026}. Photonic quantum memristors exist as single devices and small coupled pairs~\cite{Spagnolo2022,Selimovic2026,Baldazzi2026}; these demonstrations do not by themselves establish a standardized benchmark for quantum neuromorphic hardware.

The remainder of the paper is organized as follows. Section~\ref{sec:background} reviews biophysical neuron models, open quantum systems, quantum neuron models and photonic quantum memristors. Section~\ref{sec:codesign} presents the four-layer co-design strategy: the reference neuron model and its timescales, the reference network, the photonic hardware, and the benchmark with its baselines. Section~\ref{sec:impact} discusses which outcomes would change the direction of the field, Section~\ref{sec:risks} the main risks and the stage-gates, and Section~\ref{sec:conclusions} concludes.

\section{Background and state of the art}
\label{sec:background}

\subsection{From biophysical neurons to computational primitives}
\label{sec:bio}

In biological nervous systems, memory, processing and adaptation are not separated into distinct modules. A neuron's response depends on its internal state, its recent input, the state of its ion channels and its synaptic coupling to other neurons. We use biological neurons as a source of computational primitives, namely memory, thresholding, adaptation, oscillation and noise-sensitive response, and do not aim to reproduce them in microscopic detail.

The Hodgkin--Huxley model is the canonical example~\cite{HodgkinHuxley1952}. A generic conductance-based description is
\begin{equation}
C_m \frac{\dd V}{\dd t} = I_{\mathrm{ext}} - \sum_i \bar{g}_i\, x_i(V,t)\,(V - E_i),
\label{eq:hh}
\end{equation}
where $V$ is the membrane voltage, $C_m$ the membrane capacitance, $I_{\mathrm{ext}}$ an external input current, $\bar{g}_i$ the maximal conductance of ion channel $i$, $E_i$ the corresponding reversal potential, and $x_i$ the gating factor, such as $m^3h$ for sodium. The gating variables evolve with voltage-dependent rates and therefore store part of the neuron's recent trajectory; the memristive state $x$ of Section~\ref{sec:model} plays an analogous role. What matters computationally is the structure of the dynamics: a fast variable coupled to slower internal variables through nonlinear feedback.

A more detailed model is not automatically a better primitive, so we work with a hierarchy. Leaky integrate-and-fire (LIF) models describe integration, leakage and threshold crossing~\cite{Burkitt2006}. FitzHugh--Nagumo models couple a fast activation variable to a slow recovery variable~\cite{FitzHugh1961}; Morris--Lecar models keep a conductance-based interpretation in reduced dimension~\cite{MorrisLecar1981}; Izhikevich models reproduce many spiking patterns at low cost~\cite{Izhikevich2003}; and memristive LIF models add an explicit history-dependent conductance~\cite{Chua1971,Brand2026}. Related quantum models are compared in Section~\ref{sec:qneuron}.

At the network level, reservoir computing uses a fixed dynamical system to transform an input series while only a readout is trained~\cite{Jaeger2001,Maass2002}, and physical reservoir computing implements that transformation in a device~\cite{VanderSande2017}. Synapses add delays, facilitation, depression and plasticity~\cite{Markram1998}, which correspond in hardware to tunable couplings, memory elements and feedback paths. A photonic quantum neuromorphic processor is likely to operate first as such a physical reservoir. We therefore define the memory-enabled quantum neuron used here operationally, as a physically realizable open quantum module with an input--output response, at least one internal memory variable and a tunable feedback mechanism, which can be compared with simpler modules on temporal tasks.

\subsection{Open quantum systems and non-Markovian memory}
\label{sec:open}

Open quantum systems theory describes devices that exchange energy, phase and correlations with an environment~\cite{Breuer2016,BreuerPetruccione2007}. Quantum information processing usually treats these exchanges as decoherence. Here the question is when a controlled system--environment interaction can act as physical memory.

In the time-homogeneous Markovian limit the environment keeps no relevant memory on the timescale of the system, and a completely positive, trace-preserving semigroup obeys the Gorini--Kossakowski--Sudarshan--Lindblad equation~\cite{Gorini1976,Lindblad1976},
\begin{equation}
\frac{\dd\rho}{\dd t} = -\frac{i}{\hbar}[H,\rho] + \sum_k \gamma_k \Bigl( L_k \rho L_k^\dagger - \frac{1}{2}\{L_k^\dagger L_k, \rho\} \Bigr),
\label{eq:gksl}
\end{equation}
with Hamiltonian $H$, jump operators $L_k$ and rates $\gamma_k \ge 0$. Markovian models provide the reference dynamics and the baselines of this paper. When the environment has structure, a finite correlation time or delayed feedback, a memory-kernel equation of Nakajima--Zwanzig type can be used~\cite{Nakajima1958,Zwanzig1960}. For a stationary setting and a suitable initially factorized system--environment state,
\begin{equation}
\frac{\dd\rho(t)}{\dd t} = \mathcal{L}_0\rho(t) + \int_0^t \mathcal{K}(t-s)\,\rho(s)\,\dd s,
\label{eq:nz}
\end{equation}
where $\mathcal{K}$ encodes how earlier states act on the present one. Time-dependent driving can require $\mathcal{K}(t,s)$; initial correlations can add an inhomogeneous term. Past inputs can then remain physically available to the system, much as gating variables do in Eq.~\eqref{eq:hh}.

Several methods represent such memory. Pseudomode methods replace a structured environment by auxiliary modes that are themselves damped Markovianly~\cite{Garraway1997,Tamascelli2018}. For the vacuum, rotating-wave model with an exponential bath correlation, a single damped pseudomode reproduces the corresponding reduced dynamics exactly. The Lorentzian representation uses a spectral extension; a physically truncated spectrum need not give that exact exponential correlation. This is the construction used in Section~\ref{sec:model}. Hierarchical equations of motion treat finite bath correlation times at strong coupling~\cite{TanimuraKubo1989}, and delay-feedback models describe signals that return after a propagation time, as in waveguide circuits~\cite{PichlerZoller2016}.

Non-Markovianity is defined in several inequivalent ways. Information backflow appears as a temporary increase of the trace distance between two evolving states~\cite{BLP2009}; loss of completely positive divisibility of the dynamical map is another criterion~\cite{Rivas2010}; and for processes driven by a sequence of interventions, multi-time process tests give an operational definition~\cite{Pollock2018}. These measures turn memory into quantities that can be estimated and related to task performance~\cite{Breuer2016}. Whether a given amount of memory helps a task is a separate question, answered with the controls of Section~\ref{sec:model}.

\subsection{Quantum neuron models}
\label{sec:qneuron}

Quantum neuron models differ in where they place the quantum element, whether they have an internal memory, and whether they produce spike-like events. Table~\ref{tab:families} compares the main families on these three points.

Circuit-based neurons implement a threshold or perceptron-like activation on qubits. Cao et al.\ obtain the nonlinearity with repeat-until-success circuits~\cite{Cao2017}, and Tacchino et al.\ implemented a perceptron with binary-valued inputs and weights on a superconducting quantum processor~\cite{Tacchino2019}. The feed-forward realizations compared here have no retained state between evaluations; this does not exclude recurrent networks built from such units. Kristensen et al.\ proposed a spiking quantum neuron in which evolution under two Hamiltonians, read out by local measurements, gives a temporal activation; this brings spiking behaviour into the circuit setting~\cite{Kristensen2021}.

Biophysical quantum neurons start from a conductance-based circuit and quantize it. González-Raya et al.\ quantized the Hodgkin--Huxley circuit with quantum-memristor ion channels, first for a single potassium channel with a proposed superconducting implementation~\cite{GonzalezRaya2019} and then for a three-channel model in which the potassium and sodium channels are memristive~\cite{GonzalezRaya2020}. A gate-based quantum leaky integrate-and-fire neuron provides an earlier spiking example~\cite{BrandPetruccione2024}. Each of its circuits starts from the ground state, and a rotation restores the excited-state population of the previous step. The memory of this neuron is therefore a classical record of that population, whereas a stochastic quantum spiking neuron keeps unmeasured memory qubits between time steps and emits spikes by single-shot measurements of its other qubits~\cite{Chen2025SQS}. Brand, Dibenedetto and Petruccione subsequently canonically quantized a memristive leaky integrate-and-fire circuit and analysed it in a weak-coupling, adiabatic regime~\cite{Brand2026}. This model combines the three elements that matter here: a biophysically motivated spiking mechanism, an explicit memory variable in the memristive conductance, and a quantum treatment of the full circuit. It inspires the reference model of Section~\ref{sec:model}.

Photonic models place the quantum element in the light. In single-photon quantum memristors, a measurement record controls a tunable beam splitter and carries the memory of the device~\cite{Sanz2018,Spagnolo2022,Selimovic2026}. Quantum optical neural networks use nonclassical states and optical nonlinearities~\cite{Steinbrecher2019}. They are mostly feed-forward; a recurrent variant has been proposed in which retained modes are fed back into the network~\cite{Killoran2019}. Quantum reservoirs use the natural dynamics of interacting spins~\cite{FujiiNakajima2017} or bosonic modes~\cite{GarciaBeni2023}; in later models, dissipation sets the fading memory~\cite{Sannia2024}, and auxiliary qubits add non-Markovian memory~\cite{Sannia2026}.

\begin{table}
\caption{Families of quantum neuron models. ``Memory'' refers to an internal state that carries information about past inputs; ``Status'' refers to the most advanced realization reported in the cited work. Models without an internal memory do not meet the operational definition of Section~\ref{sec:bio} and are listed for comparison.}
\label{tab:families}
\tablesetup
\begin{tabularx}{\textwidth}{@{}L{2.3cm}L{1.35cm}L{3.3cm}L{3.2cm}L{1.75cm}Y@{}}
\toprule
\textbf{Family} & \textbf{Work} & \textbf{Quantum element} & \textbf{Memory} & \textbf{Spiking} & \textbf{Status}\\
\midrule
Threshold and perceptron circuits & \cite{Cao2017,Tacchino2019} & Qubit registers and controlled operations & None between evaluations & No & Gate-based demonstration\\
Spiking circuit neuron & \cite{Kristensen2021} & Qubits evolved under two Hamiltonians, then measured locally & No explicit long-term input state & Spike-like & Proposed\\
Quantized Hodgkin--Huxley & \cite{GonzalezRaya2019,GonzalezRaya2020} & Circuit model with quantum-memristor ion channels & Memristive channel variables & Yes (three-channel model) & Theory\\
Gate-based quantum LIF & \cite{BrandPetruccione2024} & One qubit with rotation gates and relaxation & Classical record of the excited-state population & Yes & Theory; simulated networks\\
Stochastic quantum spiking (SQS) & \cite{Chen2025SQS} & Circuit with separate input--output and memory qubits & Unmeasured memory qubits, kept between steps & Yes (stochastic) & Simulation; two-neuron gate-based test\\
Quantized memristive LIF & \cite{Brand2026} & Canonically quantized circuit with a memristive leak & Circuit-mode state; memristive conductance variable & Yes & Theory\\
Photonic quantum memristor & \cite{Sanz2018,Spagnolo2022,Selimovic2026} & Single-photon state and tunable beam splitter & Classical measurement record & No & Integrated photonic demonstration\\
Quantum optical neural network & \cite{Steinbrecher2019,Killoran2019} & Optical modes with Kerr or cubic nonlinear operations & None; retained modes fed back in a recurrent variant & No & Proposed\\
Quantum reservoir & \cite{Sannia2026}, \cite{FujiiNakajima2017,GarciaBeni2023,Sannia2024} & Interacting spins or bosonic modes & System state; optional structured environment & Usually no & Theory; photonic experiments (Table~\ref{tab:devices})\\
\bottomrule
\end{tabularx}
\end{table}

Among the models in Table~\ref{tab:families}, several are memoryless between evaluations or store history in a classical record; reservoir models explicitly investigate environmental memory. Markovian and non-Markovian qubit reservoirs have been compared~\cite{Sannia2026}. The photonic study proposed here distinguishes the record, system-state and auxiliary-mode contributions with the controls of Section~\ref{sec:model}, rather than inferring their usefulness from the presence of a memory element.

\subsection{Quantum memristors and photonic implementation}
\label{sec:pqm}

The memristor links resistance to the history of the applied signal~\cite{Chua1971,ChuaKang1976}. Quantum memristors extend the idea to open quantum systems with history-dependent dissipative responses~\cite{Pfeiffer2016,Salmilehto2017}. A photonic quantum memristor (PQM) realizes it optically. Its classical starting point is a generalized memristive system: an internal state obeys $\dot{x} = h(x,u,t)$ and sets the response $y = f(x,u,t)\,u$, so that for finite $f$ zero input gives zero output~\cite{Chua1971,ChuaKang1976}. In the measurement-feedback formulation, a measurement record controls a dissipative quantum channel, which the photonic implementation realizes as a tunable beam splitter with a monitored output~\cite{Pfeiffer2016,Sanz2018}. The channel at a fixed setting is linear in the density operator; nonlinear features of an input sequence arise from measurement, conditioning and feedback.

Spagnolo et al.\ used a laser-written interferometer with single-photon input and electronic feedback~\cite{Spagnolo2022}. Tomography characterized the device, while its multi-node reservoir tasks were simulated. The photon-number estimate, memory filter and thermal actuator have different timescales (Section~\ref{sec:timescales}). Di Micco et al.\ tested vacuum--one-photon coherence from a quantum-dot source and cascaded two bulk devices~\cite{DiMicco2025}. Selimović et al.\ then used an integrated PQM as a reservoir node and compared task performance with and without feedback~\cite{Selimovic2026}. In the silicon nitride (SiN) experiment of Baldazzi et al., two interferometers exchanged electronic records. A silicon-vacancy (SiV) emitter in a nanodiamond supplied the characterization photons, whereas the tests on nonlinear autoregressive moving-average (NARMA) tasks used attenuated continuous-wave (CW) light at 750\,nm~\cite{Baldazzi2026}. Similar errors for crossed and uncrossed feedback constrain the result for those observables, not every possible quantum-input task. A theoretical study found memory effects in the coherence of a single PQM, and in the coherence and entanglement of correlated photons sent through two PQMs; it also ran the PQM as a quantum circuit on an IBM processor~\cite{FerraraLoFranco2025}.

Other experiments test complementary resources. In a continuous-variable (CV) reservoir, Paparelle et al.\ measured the first squeezed supermode by homodyne detection and fed its quadrature variance back to the pump phase~\cite{Paparelle2026}. Each step generates a new squeezed state, so only this classical feedback carries memory between steps. The linear-memory tests also used spatial multiplexing, emulated with sequential runs. Their measured XOR and linear-memory tests are distinct from simulated extensions. A separate optical-loop proposal retains a state between interactions~\cite{GarciaBeni2023}. Cimini et al.\ demonstrated static classification with a Gaussian boson sampler (GBS) using more than 400 frequency modes and ensemble mean/covariance features~\cite{Cimini2026}. Di Bartolo et al.\ compared distinguishable and indistinguishable pairs in a four-mode feedback circuit and found a benefit for the latter in nonlinear tasks, but not in linear memory capacity~\cite{DiBartolo2026}. A feedback-off run, with indistinguishable pairs only, removed the memory. In a separate analysis, reshuffling the inputs of a NARMA task removed their temporal correlations for both pair types, and the reservoir then failed the task.

Photon-number-resolving readout has also been analysed for optical reservoirs~\cite{Nerenberg2025}, and a programmable measurement-feedback architecture with threshold detectors has been studied numerically~\cite{Ekici2026}. In a qubit reservoir, feeding projective-measurement outcomes back into the system can restore fading memory of past inputs~\cite{Kobayashi2024}. A preprint on a 16-mode squeezed-light chip re-encodes earlier inputs and last-cycle first-order photon statistics in each input and reports two tasks with the phase shifters of its reservoir core at zero bias~\cite{WangQRC2026}; this is not a measurement of zero preparation, receiver or system energy. Classical photonic reservoirs and phase-change spiking networks remain important hardware and computational references~\cite{Vandoorne2014,Feldmann2019}. Table~\ref{tab:devices} separates quantum resource, memory carrier, demonstrated evidence and open question. Against this background, we propose to test how retaining an auxiliary optical mode changes the performance difference between distinguishable and indistinguishable photon pairs at a fixed incident pair budget.

\begin{table}
\caption{Photonic quantum neuromorphic devices. ``Quantum resource'' is the non-classical element of the scheme; ``Memory'' is the carrier of information about past inputs. Entries describe the cited studies. A fixed trained readout is not counted as memory, and separate proposals are not combined into one demonstrated device.}
\label{tab:devices}
\tablesetup
\begin{tabularx}{\textwidth}{@{}L{2.2cm}L{3.3cm}L{3.05cm}L{105.9pt}Y@{}}
\toprule
\textbf{Device} & \textbf{Quantum resource} & \textbf{Memory} & \textbf{Shown} & \textbf{Open question}\\
\midrule
Dual-rail PQM~\cite{Spagnolo2022,Selimovic2026} & Single photon in two paths & Classical record sets the tunable loss & Device tomography and simulated network tasks~\cite{Spagnolo2022}. Single-node reservoir experiments with feedback enabled and disabled~\cite{Selimovic2026}. & Trained multi-cell processor; total cost\\
Single-rail and cascaded PQM~\cite{DiMicco2025} & Vacuum--one-photon coherence (quantum-dot source) & Classical measurement record & Two cascaded bulk devices & Integrated cascade and loss\\
Coupled PQMs~\cite{Baldazzi2026} & Single photons (characterization only) & Crossed classical records on two SiN interferometers & NARMA with attenuated CW laser; similar errors for crossed and uncrossed feedback & Quantum-input tasks; about 20\,dB total insertion loss\\
CV reservoir \cite{GarciaBeni2023,Paparelle2026} & Multimode squeezed light, homodyne readout & Measured variance fed back to pump phase; optical loop separately proposed & XOR and linear memory measured; parity and forecasting simulated & Receiver cost; retained-loop loss\\
GBS and count-feature maps~\cite{Cimini2026,Nerenberg2025} & Squeezed light with mean and covariance features; Fock inputs with resolved counts & None (static feature maps) & Static classification measured with more than 400 frequency modes; count-resolved study numerical & Temporal validation and measurement cost\\
Photon-pair feedback reservoir~\cite{DiBartolo2026} & Two-photon interference & Measured output probabilities fed back to circuit phases & Four-mode circuit; indistinguishable pairs better on nonlinear tasks, not in linear memory capacity & Separating feature and record effects; cost\\
Squeezed-light chip reservoir~\cite{WangQRC2026} & 16 squeezed-vacuum sources on chip; single-mode counts and coincidences & Earlier inputs and last-cycle first-order photon statistics, re-encoded & Preprint: delayed recall on a 16-mode chip; Iris and Mackey--Glass also with a zero-bias core & Independent replication; full-system power\\
Record-sharing proposals \cite{Ekici2026,Lim2026} & Photon interference in programmable circuits (modelled) & Local or routed classical records & Numerical architectures; finite-record assumptions differ & Acquisition, stability and hardware validation\\
Quantum optical neural networks \cite{Steinbrecher2019,Killoran2019} & Kerr or cubic nonlinear operations & None; retained modes in a recurrent variant & Theoretical architectures & Useful few-photon nonlinearity and loss\\
Classical neuromorphic photonics \cite{Vandoorne2014,Feldmann2019} & None & Recurrent fields; phase-change states & Reservoir and spiking-network experiments & Physical controls and system-level comparisons\\
\bottomrule
\end{tabularx}
\end{table}

\subsection{Device landscape and physical memory}
\label{sec:landscape}

Established silicon, SiN and compound-semiconductor processes supply routing, sources and actuators. A reusable quantum-memristive cell needs in addition defined optical ports, timing interfaces, loss budgets and statistical device models, so the platform and the primitive mature at different rates~\cite{Bogaerts2020,PsiQuantum2025}.

\begin{figure}
\centering
\includegraphics[width=\textwidth]{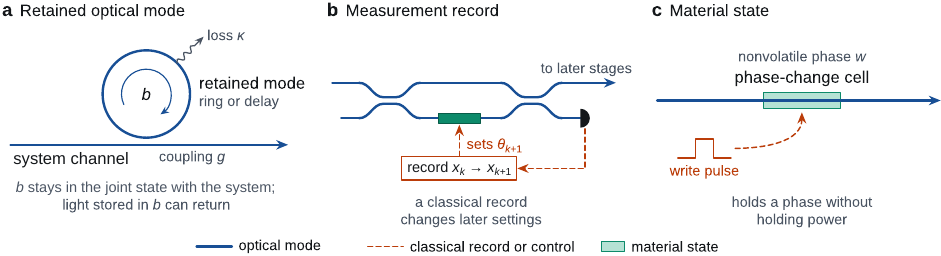}
\caption{Physical memory carriers in a photonic cell. Retained optical modes, a classical measurement record and a programmed material bias have different persistence and tests. The latter can store a weight rather than input history. The line in panel~a is a travelling system channel, not the ring mode $a$ of Figure~\ref{fig:codesign}b. In panel~b, a detection in step $k$ updates the record from $x_k$ to $x_{k+1}$, which sets $\theta_{k+1}$. Neither retention nor device geometry alone establishes genuinely quantum memory~\cite{Pollock2018,GiarmatziCosta2021}.}
\label{fig:carriers}
\end{figure}

Three physical carriers of memory are available: a retained optical or auxiliary mode, a stored measurement record, and a material or electronic bias (Figure~\ref{fig:carriers}). They can coexist. A classical record can produce non-Markovian reduced dynamics when it is left out of the system description, and a Markovian system can still hold past-input information in its present state. The coupled PQMs of Ref.~\cite{Baldazzi2026} are non-Markovian in this measurement-feedback sense, which differs from the open-system memory of an engineered quantum environment, such as auxiliary qubits~\cite{Sannia2026}. A claim about non-Markovian memory therefore needs a stated system boundary and an operational temporal test, and a claim about genuinely quantum memory needs a further test that excludes classical-memory explanations~\cite{Pollock2018,GiarmatziCosta2021}.

A ring or delay sets a timescale; reduced non-Markovianity also depends on coupling, loss, initial state and interventions~\cite{Garraway1997,PichlerZoller2016}. Keeping an auxiliary mode in the mathematical description differs from keeping it physically between interactions. Dissipation can improve selected reservoir tasks~\cite{Sannia2024}. In a numerical qubit reservoir with auxiliary qubits, Mackey--Glass forecasting was best at the intermediate one of three tested degrees of non-Markovianity, and non-Markovian dynamics gave memory revivals at longer delays~\cite{Sannia2026}. A preprint on a simulated spin chain with fractional-order dissipation reports a different, model-dependent trade-off: more memory of recent inputs and less long-range retention~\cite{Nigro2026}. The photonic experiments compared here do not establish the same structured-environment task benefit. The Route~B tests address that question under specified preparation, loading and readout constraints.

Recent material-memory results illustrate a different route to persistence. Nanostructured Sb$_2$Se$_3$ devices improve programming endurance, but the lowest-loss continuous and highest-endurance segmented geometries are distinct~\cite{Dutta2026}. An oxygen-implanted thin-film lithium-niobate memristor reports 3-bit (eight-level) nonvolatile, all-optical programming~\cite{Gao2026}. These results concern retained material settings, not coherent storage of an unknown optical state. Optical write-pulse energy is also distinct from total source, control and readout energy. They motivate program-and-hold bias elements, while each proposed quantum-path placement still requires its own loss and stability tests.

Several recent studies address parts of this programme. For a single-photon polarization memristor, Bartkiewicz et al.\ derive an exact exponential kernel for the mean feedback register, find the record-driven device unsteerable under stated assumptions, and propose a steering test with loss budgets for a coherent delay-loop extension~\cite{Bartkiewicz2026}. Tunable non-Markovianity from auxiliary qubits has been proposed for bosonic quantum memristors~\cite{Tang2023}, and coherent delayed feedback as an engineered memory kernel for a quantum reservoir, simulated with zero-delay and mean-field controls~\cite{Jiang2026}. A recent survey classifies quantum reservoirs by where temporal memory resides (a retained quantum state, a measurement record or a classical window) and asks for classical baselines with a comparable tuning budget~\cite{Tariq2026}. This roadmap differs in scope: it places record and retained-mode memory in one photonic model with a separate control for each, including a Markovian control with matched stationary response (Section~\ref{sec:model}), and ties the proposed tests to integrated-photonic timescales, loss and counting budgets (Sections~\ref{sec:timescales} and~\ref{sec:layer3}) and to mechanism-matched classical baselines (Section~\ref{sec:baselines}).

\section{Co-design strategy}
\label{sec:codesign}

\begin{figure}
\centering
\includegraphics[width=\textwidth]{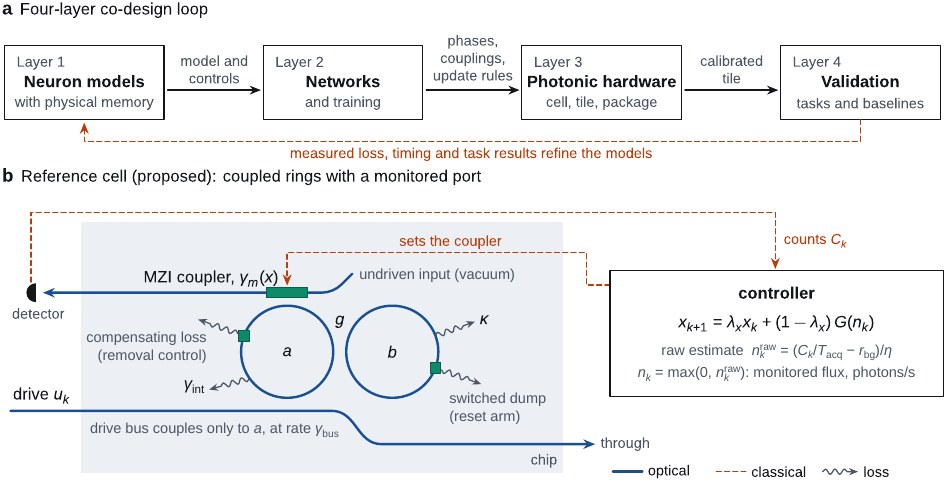}
\caption{Four-layer co-design loop and proposed coupled-ring reference cell. A Mach--Zehnder interferometer (MZI) coupler on the drop port sets $\gamma_m(x)$; $\gamma_u = \gamma_{\mathrm{bus}} + \gamma_{\mathrm{int}}$ sums the drawn bus coupling and intrinsic loss, each counted once; Section~\ref{sec:validation} gives a proposed split. The drive bus couples only to $a$ and bends away from $b$; the second input of the drop coupler is undriven. Ring $b$ has its own loss bath and couples coherently through $g$~\cite{Garraway1997,Tamascelli2018}. Two optional control ports are drawn: a switched dump on $b$ for the reset arm and a compensating loss on $a$ for the removal control (Section~\ref{sec:model}). The raw count estimate $n_k^{\mathrm{raw}}$ is clipped at zero inside the controller before the update and assumes calibrated linear/resolved photon counting; threshold receivers require the response model in Section~\ref{sec:model}. Counts estimate a record for a later controller update. This cell is proposed, not demonstrated.}
\label{fig:codesign}
\end{figure}

The strategy has four layers: quantum neuron models, networks and training, photonic hardware, and application validation (Figure~\ref{fig:codesign}a).

The model layer defines primitives with memory and adaptation; the network layer tests whether they compose into temporal processors; the hardware layer limits which forms of memory, feedback and readout are realistic; and the validation layer compares the result with Markovian, classical and quantum machine-learning baselines. Hardware constraints and benchmark results are fed back into the models. Figure~\ref{fig:codesign}b shows how the reference neuron model of Section~\ref{sec:model} maps onto a photonic cell.

\subsection{Layer 1: quantum neuron models with physical memory}
\label{sec:layer1}

The first layer develops quantum neuron models inspired by Hodgkin--Huxley, Morris--Lecar, FitzHugh--Nagumo, Izhikevich and memristive leaky integrate-and-fire dynamics. Mechanisms such as voltage-dependent response, slow recovery, adaptive conductance and excitability are expressed as Hamiltonian terms, dissipative channels, structured reservoirs, measurement-conditioned feedback or memristive state variables. The memristive case, introduced in Sections~\ref{sec:bio} and~\ref{sec:qneuron}, is the most direct bridge from device physics to spiking dynamics. The reference model below has explicit memory-enabled and fixed-setting Markovian controls; related neuron models are candidates for subsequent development. The open questions are which dynamical regimes (relaxation, excitability, oscillation, bifurcation) each version supports, and in which of them the memory improves a task.

\subsubsection{A minimal memory-enabled neuron model}
\label{sec:model}

We use the following reference model. It is inspired by the quantum memristive leaky integrate-and-fire neuron of Ref.~\cite{Brand2026} and uses a memristive state variable of the same kind, but it is not derived from that circuit. A neuron mode $a$ is driven by the complex input amplitude $u_k$ and decays at a total rate $\gamma(x) = \gamma_m(x) + \gamma_u$ that depends on a bounded memristive state $x \in [0,1]$: the part $\gamma_m(x)$ leaves through the monitored port, and $\gamma_u$ collects bus coupling and intrinsic loss. The mode is also coupled to a single damped pseudomode $b$, the Markovian embedding of a structured environment with a Lorentzian spectral density of full width $\kappa$~\cite{Garraway1997,Tamascelli2018}. Each input sample is held for an input step of duration $\Delta t_{\mathrm{in}}$. In a frame rotating at the drive frequency, and with $\hbar = 1$, the joint state of neuron and pseudomode evolves during input step $k$ as
\begin{equation}
\begin{aligned}
\dot{\rho} &= -i[H_k,\rho] + \gamma(x_k)\,\mathcal{D}[a]\rho + \kappa\,\mathcal{D}[b]\rho,\\
H_k &= \Delta a^\dagger a + \Delta_b b^\dagger b + (u_k a^\dagger + u_k^* a) + g(a^\dagger b + a b^\dagger),
\end{aligned}
\label{eq:model}
\end{equation}
where $\mathcal{D}[L]\rho = L\rho L^\dagger - \{L^\dagger L,\rho\}/2$. Detunings $\Delta$, $\Delta_b$, coupling $g$ and drive $u_k$ have units of inverse seconds under $\hbar = 1$; $\kappa$ is an energy-decay rate and the Lorentzian full width in angular frequency. At each controller update, the state uses a measured statistic. In the linear-counting reference it is the emitted monitored flux $n_k$, in photons per second,
\begin{equation}
x_{k+1} = \lambda_x x_k + (1-\lambda_x)\,G(n_k), \qquad \lambda_x = e^{-T_{\mathrm{update}}/\tau_x}, \qquad \gamma_m(x) = \gamma_0 + \gamma_1 x.
\label{eq:update}
\end{equation}
The map $G$ is bounded in $[0,1]$. A reference choice is $G(n) = q/(1+q)$ with $q = \max(n,0)/n_*$, where $n_* > 0$ is measured under a declared nonzero reference input. The clipping and scale are identical in software and hardware. The affine monitored rate is a local coupler calibration, with $\gamma_0 > 0$, $\gamma_0 + \gamma_1 \ge 0$ and $\gamma_u \ge 0$; total damping remains $\gamma_m + \gamma_u$. Here $T_{\mathrm{update}}$ is the interval between the model's causal state updates, not necessarily the electronic command tick $T_{\mathrm{cmd}}$. Equation~\eqref{eq:update} assumes one update per input step. Route~B can instead hold $x$ fixed while several optical bins evolve; input bins, repeated trials and controller updates then have separate indices.

In the mean-record approximation, $n_k$ is the acquisition-window average of $\gamma_m(x_k)\langle a^\dagger a\rangle$. Linear photon counting with efficiency $\eta > 0$ and background rate $r_{\mathrm{bg}}$ gives the estimator $\widehat{n}_k = \max\{0,(C_k/T_{\mathrm{acq}} - r_{\mathrm{bg}})/\eta\}$ at an undriven drop port. This requires number resolution, resolved arrivals, or a validated low-occupancy regime, as well as negligible saturation. An unresolved on/off detector instead has $P_{\mathrm{click}} = 1 - \sum_{n\ge 0} P(n)(1-\eta)^n$ without background; dividing clicks by $\eta$ does not generally recover mean photon number~\cite{Sperling2012}. Such experiments use calibrated click and joint-click features and a separately calibrated controller map. Here $P(n)$ refers to the photon-number distribution at the detector input within its resolving gate; losses before that plane are included in the optical model. A driven through port includes input--output interference~\cite{GardinerCollett1985}. Nonlinear feedback generally obeys $\mathbb{E}[G(n_k)] \neq G(\mathbb{E}[n_k])$, so hardware comparisons use finite sampled records and conditional evolution, not only expected flux. Increasing $\eta$ at fixed $\gamma_m$ improves collection without adding cavity loss; increasing $\gamma_m$ changes that loss.

For a coherent bus amplitude $\beta_{\mathrm{in}}$, in square-root photons per second, and coupling $\gamma_{\mathrm{bus}} \le \gamma_u$, our phase convention gives $u_k = i\sqrt{\gamma_{\mathrm{bus}}}\,\beta_{\mathrm{in}}$~\cite{GardinerCollett1985}. At a given $\gamma_u$, a smaller $\gamma_{\mathrm{bus}}$ loads less of the same input, so a numerical instance states $\gamma_{\mathrm{bus}}$ and the intrinsic rate $\gamma_{\mathrm{int}} = \gamma_u - \gamma_{\mathrm{bus}}$ separately. From vacuum, the linear model with intensity-only readout is invariant under a global sign reversal of the entire drive history. A sign change in one bin can interfere with a retained field. We therefore choose an explicit offset $u_k = u_0(1+\epsilon s_k)$, $u_0 > 0$, $0 < \epsilon < 1$, or a phase-reference encoding. Travelling single photons require a quantum-input or cascaded-source model~\cite{Gardiner1993,Baragiola2012}; replacing $u_k$ by a number does not prepare a Fock state.

The model contains three memories. The record $x$ stores a filtered output history. For $g = 0$ and an adiabatically following mode, $\langle a_{\mathrm{out}}\rangle \propto \sqrt{\gamma_m(x)}\,u/[\gamma(x)/2 + i\Delta]$. This quasi-static field vanishes with the drive, whereas a stored transient can emit after the drive reaches zero. A pinched hysteresis loop is consequently a property of the selected observable, update law and operating point~\cite{Pfeiffer2016,ChuaKang1976,Salmilehto2017}. Slow-drive closure requires a unique stable quasi-static branch; monotonic bounded $G$ alone does not exclude bistability. Loop area and stability are measured rather than guaranteed.

The second memory is the pseudomode. At $\Delta_b = 0$, rapid auxiliary relaxation relative to $g, \gamma, |\Delta|$ and modulation permits elimination with $\Gamma_{\mathrm{eff}} = 4g^2/\kappa$. For the undriven, resonant, fixed-$x$ model with initially empty $b$ and vacuum loss baths, the single-excitation amplitude $c(t)$ revives in modulus if and only if $g > 0$ and $\kappa < \gamma + 4g$ (Appendix~\ref{app:derivations}). This supports a specified trace-distance backflow test~\cite{BLP2009}. It includes real-pole revivals when $\gamma > \kappa$, not just damped oscillations. Classical coupled-mode amplitudes reproduce this transfer revival, not every photon-counting statistic. For $\gamma = 0$, first revived populations are approximately 0.164\%, 1\% and 2.66\% at $g/\kappa = 0.35, 0.423, 0.5$; at $g/\kappa = 0.5$ and $\gamma = \kappa$, the value falls to 0.449\%. Visibility depends on total loss and uncertainty, not a universal coupling threshold. The third memory is the finite lifetime of $a$, present even at $g = 0$ and fixed $x$.

\begin{table}
\caption{Memory mechanisms and distinct controls. No intervention is assumed to alter only one physical property.}
\label{tab:controls}
\tablesetup
\begin{tabularx}{\textwidth}{@{}L{2.9cm}L{2.3cm}Y@{}}
\toprule
\textbf{Mechanism} & \textbf{Parameter} & \textbf{Control}\\
\midrule
Record & $\tau_x, \gamma_1$ & Clamp the state at a training-selected value; separately implement the same update law in software.\\
Auxiliary mode & $g, \kappa$ & Retain $b$; separately reset it at specified boundaries; separately remove it and add $\Gamma_{\mathrm{eff}}\mathcal{D}[a]$. Only removal is stationary-response-matched at fixed $x$ and $\Delta_b = 0$. Task controls also need sensitivity to the encoded input.\\
System lifetime & $\gamma$ & Set $g = 0$, clamp $x$, reset $a$ or wait several lifetimes; account for changed gain and preparation.\\
Quantum input / output & State and observable & Use independently calibrated classical-source statistics with the same modes. Exact few-photon simulation is a separate verification model.\\
\bottomrule
\end{tabularx}
\end{table}

Each memory has a control (Table~\ref{tab:controls}). For constant coherent drive, fixed $x$, $\Delta_b = 0$ and $\kappa > 0$, the exact steady amplitude is $\langle a\rangle = -iu/[(\gamma + \Gamma_{\mathrm{eff}})/2 + i\Delta]$, for any $g/\kappa$ with a stable damped response (Appendix~\ref{app:derivations}). Removing $b$ and adding unmonitored vacuum loss $\Gamma_{\mathrm{eff}}\mathcal{D}[a]$ matches this stationary coherent response and its mean monitored flux. It does not match every transient or quantum statistic. This is a fixed-setting Markovian optical control; active record feedback can still make the reduced optical process history dependent~\cite{Pollock2018}. A separate reset arm applies $\rho_{ab} \mapsto \Tr_b(\rho_{ab}) \otimes \ket{0}\bra{0}_b$ at declared bin boundaries. Reset timing, disturbance of $a$ and preparation cost are included; this arm is not claimed to be statically matched.

The auxiliary also adds a state variable. A classical coupled-mode control therefore retains both amplitudes and uses the counting statistics of its declared classical source plus independently calibrated technical noise. Quantum joint statistics are not fitted into that noise. An exact few-photon simulator serves a separate model-verification role. Freezing $x$, removing $b$ or accelerating decay also changes operating point, state dimension or gain; these side effects accompany each comparison.

\paragraph{Hardware realizations.} Equation~\eqref{eq:model} describes the retained-mode version of the photonic primitive (Route~B in Section~\ref{sec:routes}). A proposed Route~B cell is a pair of coupled microrings (Figure~\ref{fig:codesign}b). Ring $a$ is fed from a bus waveguide and emptied into the monitored drop port through a Mach--Zehnder interferometer (MZI) coupler that sets $\gamma_m(x)$; bus coupling and intrinsic loss give the unmonitored rate $\gamma_u$. Ring $b$ is coupled to ring $a$ at a rate $g$ set by the gap and damped at $\kappa$. Coupling also loads and shifts the rings, so independent control of $g$, $\gamma_m$ and $\Delta$ has to be shown. The record-mediated version (Route~A) has no retained mode and processes fresh optical inputs; it is described by the quantum instrument of Eq.~\eqref{eq:instrument}. The two share one channel: for $g = 0$, no drive, fixed $x$ and loss into vacuum, an excitation survives a time $T$ with probability $e^{-\gamma T}$ and reaches the monitor with probability $(\gamma_m/\gamma)(1 - e^{-\gamma T})$. When all decay is monitored, this is the beam splitter of Eq.~\eqref{eq:mzi} with
\begin{equation}
R\bigl(\theta(x)\bigr) = 1 - e^{-\gamma(x)T},
\label{eq:channel}
\end{equation}
and $x$ the controller state. The equivalence holds for this channel, not for the dynamics of a driven cavity. In the all-monitored limit the bus coupling is zero, so the drive bus cannot load the excitation. For the all-monitored decay test, we therefore prepare the excitation in $a$ before isolating the loading port. At fixed $x$ we test coupled-mode dynamics. With feedback enabled, we test how the record changes the monitored fraction for repeated identical probe inputs.

The auxiliary-free control needs a physical implementation. One option detunes $b$ well beyond the coupling and relevant signal bandwidth, compensates the residual frequency shift, and adds calibrated loss to a dump port of $a$. The residual added energy decay is $g^2\kappa/[\Delta_b^2 + (\kappa/2)^2]$; the dump is adjusted so that the total replacement matches $\Gamma_{\mathrm{eff}}$. A separate single-ring control is an alternative. Matching is checked at the reference drive frequency and monitored port, not assumed for a broadband pulse. Selective reset requires decoupling or rapid emptying of $b$ while measuring disturbance of $a$. Detuning $b$ suppresses transfer but can leave energy stored in it. The reset arm therefore uses an independent switched dump on $b$, and the removal control uses a separate compensating loss on $a$ (Figure~\ref{fig:codesign}b). With $b$ isolated from $a$, a residual energy of 1\% after a window of $0.1/\kappa$ requires a total dump rate of at least $46.1\kappa$. That window is 100\,ps for the 1-ns bins of the reference configuration and 10\,ps for a tenfold faster clock (Section~\ref{sec:validation}). It must also exceed the round trip of $b$, because a ring cannot be emptied in less than one round trip. Residual energy, switching time and disturbance of $a$ are measured. A heater can set a static detuning; it is not a nanosecond reset switch. Separate thermal controls for the coupling and the resonance phase of a microring have been demonstrated~\cite{Heine2026}; those measurements support static tuning, and picosecond reset remains an open engineering requirement. The same separation is needed when the record tunes $\gamma_m$: a phase shifter in one arm of the MZI coupler also shifts the resonance of ring $a$, by about $0.9\kappa$ (more than $g$) over the full range of $x$ for the 262-ps ring of Section~\ref{sec:timescales} at the reference rates of Section~\ref{sec:validation} and $1/\kappa = 1$\,ns. A push-pull drive cancels this shift in a balanced coupler, and a trim phase shifter on ring $a$ removes the remainder; otherwise $\Delta$ in Eq.~\eqref{eq:model} depends on $x$.

\subsubsection{Timescales}
\label{sec:timescales}

The memories act on different timescales (Table~\ref{tab:timescales} and Figure~\ref{fig:tile}b). At 1550\,nm, loaded $Q_L = 10^5$--$10^7$ gives $\tau_E = Q_L/\omega_0 \simeq 0.08$--$8$\,ns. A 1\,\us{} delay needs about 150\,m of waveguide at an illustrative group index of two. At 1.77\,dB/m, the lowest loss reported for the thin-core SiN of Ref.~\cite{Bose2024} (median 3.26\,dB/m over 1520--1630\,nm), that length loses about 265\,dB; at the 0.034\,dB/m reported at 1615\,nm in Ref.~\cite{Liu2022}, it loses about 5.1\,dB. The thin-core group index is about 1.46, so that platform would need about 205\,m and 362\,dB. A separate cryogenic detector--amplifier--logic--modulator experiment reported a total feed-forward latency of $(23 \pm 3)$\,ns~\cite{Thiele2025}; this is neither a general speed bound nor a PQM probability-estimation cycle.

Ring size sets a further limit on the optical clock. The thin-core ring of Ref.~\cite{Bose2024} has a radius of 8.5308\,mm and a group index of 1.4642, which imply a round trip of about 262\,ps and a free spectral range (FSR) of about 3.82\,GHz. A 1-ns bin then lasts 3.82 round trips and a 100-ps bin 0.382; the quarter-bin detection gates of the fast benchmark (Section~\ref{sec:validation}) are 250\,ps and 25\,ps. For $\gamma_{\mathrm{int}} = 0.01\kappa$ and a bin duration of $1/\kappa$, ring $a$ needs an intrinsic $Q$ of 121.5 million at 1\,ns and 12.15 million at 100\,ps; the best intrinsic $Q$ in Ref.~\cite{Bose2024} was 14.9 million. Both are design cases, not measured operating points. At 100\,ps, one bin is shorter than a round trip in that ring, and at 1\,ns a quarter-bin gate is comparable to one. The single-mode description of Eq.~\eqref{eq:model} does not resolve such intervals, and the round trip also exceeds both reset windows of Section~\ref{sec:model}. A faster implementation requires a separate check of bend loss, FSR, pulse spectrum and transient response against a multimode or delay model.

A different loss budget is available at 1\,ns. At the best intrinsic $Q$ of Ref.~\cite{Bose2024}, $\gamma_{\mathrm{int}}/\kappa \approx 0.0816$. Keeping $\gamma_{\mathrm{bus}}/\kappa = 0.04$ and reducing $\gamma_m/\kappa$ at $x = 0.5$ from the reference value of 0.25 (Section~\ref{sec:validation}) to 0.1784 preserves $\gamma/\kappa = 0.30$ and the predicted first revival of the isolated cell, 1.39\% of the initial population (Table~\ref{tab:gates}). With $g$, $\kappa$ and the inputs unchanged, ideal single counts fall to 71\% and coincidences to 51\% of the reference. This is an option, not a new reference configuration. It requires refitting the actuator law $\gamma_m(x)$ over its full range, because the reference slope would make $\gamma_0$ negative.

In the integrated PQM, $T_{\mathrm{cmd}} = 50$\,\us{} reflects a 20-kSa/s command loop. Successive 100-ms filtered estimates overlap, and the 4.62-Hz actuator cutoff corresponds to about 34\,ms for a first-order time constant~\cite{Spagnolo2022}. The bulk PQM used 4-s exposures plus approximately 200\,ms feedback latency~\cite{DiMicco2025}; the coupled PQMs used 20-s acquisition bins with additional communication and phase-setting overhead~\cite{Baldazzi2026}. These timings describe different boundaries. A click probability near one half needs 2,500 independent trials for absolute standard error 0.01; at an assumed usable 50-MHz rate, that particular estimator takes 50\,\us{} (Appendix~\ref{app:timing}). Event-driven control and other estimators have different costs. If each trial's outcome updates the record directly, Eq.~\eqref{eq:update} with an identity map $G$ is itself the estimator, with stationary variance $p(1-p)(1-\lambda_x)/(1+\lambda_x)$ for independent trials of click probability $p$; the same standard error at $p = 1/2$ needs $\lambda_x \approx 0.9992$, an effective window of about 2,500 trials.

\begin{table}
\caption{Timescales and their roles. Lifetimes and delays are calculations for stated parameters; published timing examples describe different apparatus boundaries. Moisture-code lags are domain-model references, not proven task requirements.}
\label{tab:timescales}
\tablesetup
\begin{tabularx}{\textwidth}{@{}L{3.45cm}L{6.4cm}Y@{}}
\toprule
\textbf{Quantity} & \textbf{Value / source} & \textbf{Meaning}\\
\midrule
Retained ring & 0.08--8\,ns for $Q_L = 10^5$--$10^7$, 1550\,nm & Energy lifetime; input loading and readout are separate.\\
Waveguide delay & 6.7\,ns/m for $n_g = 2$ & Retention and propagation loss must be budgeted jointly.\\
Feed-forward latency & $(23 \pm 3)$\,ns total, reported for a cryogenic chain~\cite{Thiele2025} & One apparatus; not a universal Route~A bound.\\
Command tick $T_{\mathrm{cmd}}$ & 50\,\us; 20\,kSa/s integrated PQM~\cite{Spagnolo2022} & Commands can use overlapping filtered records.\\
Estimator / actuator & 100-ms filter; 4.62-Hz cutoff (34-ms first-order time constant)~\cite{Spagnolo2022} & Distinct estimation and response times, not the command tick.\\
Exposure / bin & 4-s exposure plus about 0.2-s feedback~\cite{DiMicco2025}; 20-s acquisition bins plus setting/communication~\cite{Baldazzi2026} & Source-specific complete-cycle overhead is added once.\\
Probability estimate & 2,500 trials at 50\,MHz: 50\,\us{} ideal & Absolute standard error 0.01 at probability one half.\\
Record $\tau_x$ / bias & Selected retention; nonvolatile material-dependent storage~\cite{Youngblood2023} & Across model updates; bias need not store input history.\\
Data / moisture lags & 1-day data step; nominal 0.7--52-day Fire Weather Index (FWI) lags~\cite{VanWagner1987} & Choose useful history by validation and ablation.\\
\bottomrule
\end{tabularx}
\end{table}

Under that batch-estimation schedule, nanosecond optical retention cannot bridge controller updates. Route~B instead presents several samples inside an optical trial and repeats the complete causal sequence when ensemble features are needed. Bin spacing follows loading, exchange, loss and readout, not $1/\kappa$ alone. Buffered daily data can be replayed rapidly, but buffering and preparation remain resources. For live daily arrivals, the reference design retains history in its controller, so the initial fire benchmark tests Route~A against classical implementations of the same filtered history. The nominal fuel-moisture lags motivate candidate horizons; useful task memory is established by validation and history ablations.

\subsubsection{Hypotheses, inputs and evidence}
\label{sec:hypotheses}

Two hypotheses follow, one for each route. For Route~A, a cell whose memory is the controller record of Eq.~\eqref{eq:update} improves selected slow temporal tasks over the same cell with its record frozen, and matches or exceeds classical models of the same filtered history. For Route~B, task-matched environmental memory improves selected fast temporal tasks over the stationary-response-matched Markovian control, at the same number of measured features and training budget.

Stationary matching has limits. The replacement loss matches one drive frequency, while removing $b$ also changes the bandwidth, the transient response and the number of modes. In a separate single-cell sweep, we therefore vary $g$ and $\kappa$ at fixed $4g^2/\kappa$, physical bin duration and total loss of $a$. We measure the free-decay revival and task performance separately to test whether the two vary together. At the reference rates, the revival condition of Section~\ref{sec:model} holds only for $\kappa$ below 4.58 times its reference value, so the sweep can cross that boundary at a fixed stationary response.

The two routes also act on different clocks, so separate benchmarks cannot establish what optical retention adds when the controller already carries history. In a supplementary simulation, we test the retained and matched-removal devices with feedback enabled and clamped, with the same input histories, target, photon budget and readout. The record updates between windows. To test both timescales, we predict the product of the previous window's mean input and the previous symbol in the current window; the two factors are also scored separately. We compare the effect of retention under each feedback setting, without presupposing its sign, and test reset separately. The benchmark protocols of Section~\ref{sec:validation} are unchanged.

The relationship between information backflow and performance is measured, not assumed to be monotonic: in a qubit reservoir coupled to auxiliary qubits, Mackey--Glass forecasting was best at the intermediate one of three tested degrees of non-Markovianity~\cite{Sannia2026}. A negative result constrains the tested architecture, parameter regime and task. Table~\ref{tab:comparisons} lists what each comparison can establish.

Coherent or vacuum inputs, coherent drive, passive linear coupling and vacuum loss admit a classical amplitude description; coherent-state photon counting also has a classical stochastic-intensity description. Nonclassical inputs can nevertheless be easy to simulate. Single-photon wavepackets use a cascaded-source description~\cite{Gardiner1993}; photon-pair tests require the total retained-excitation cutoff, not merely the number launched per pulse. Here pairs with joint-count features are the selected interference-resource control, not the first possible evidence of quantum behaviour. Single-photon nonclassical statistics and Gaussian squeezing remain quantum even where efficient classical calculations exist~\cite{Sperling2012,Bartlett2002}. The all-Gaussian preparation, operation and quadrature-measurement class is efficiently simulable; leaving it alone proves neither hardness nor practical advantage.

\begin{table}
\caption{Complementary comparisons and their evidential limits. Quantum effects can occur in Markovian devices; genuinely quantum memory requires its own witness.}
\label{tab:comparisons}
\tablesetup
\begin{tabularx}{\textwidth}{@{}L{6.4cm}Y@{}}
\toprule
\textbf{Comparison} & \textbf{Supported interpretation}\\
\midrule
Retained versus explicitly reset auxiliary & Contribution of retained state under that intervention, including reset disturbance and cost.\\
Auxiliary dynamics versus stationary-matched removal & Effect of changed dynamics at fixed controller setting; state dimension and spectra still differ.\\
Quantum implementation versus declared physical controls & Contribution of a specified quantum resource to a stated observable or task; no general computational advantage follows.\\
Multi-time quantum-memory witness~\cite{Pollock2018,GiarmatziCosta2021} & Evidence excluding the classical-memory explanations addressed by the witness; distinct from a population revival.\\
Retention contrast in both pair conditions & Tests whether the specified intervention has a distinguishability-dependent effect. Changes to gain, survival and noise prevent an automatic causal-pathway interpretation.\\
\bottomrule
\end{tabularx}
\end{table}

Memory in the dynamics is assessed by trace-distance backflow~\cite{BLP2009}, divisibility~\cite{Rivas2010} and, for sequences of interventions, a multi-time process test~\cite{Pollock2018}. Linear memory capacity and nonlinear information-processing capacity instead quantify which past-input functions the measured features retain~\cite{Dambre2012}. Their input distribution, sample size and feature rank are stated. A threshold on $n_k$ followed by reset or refractory loss supplies a spike-like event rule; excitability, recovery and adaptation must then be tested before claiming an implemented spiking neuron. A related circuit-level memristive LIF model is derived in a weak-coupling, adiabatic regime in Ref.~\cite{Brand2026}.

\subsection{Layer 2: network scaling, learning rules and software interfaces}
\label{sec:layer2}

The second layer composes single-neuron primitives into networks and asks whether their memory mechanisms remain useful at that scale. Reservoir architectures are the natural first step: a fixed or weakly tunable physical substrate transforms the input, and only the readout is trained. This suits photonic hardware, where training every internal parameter is difficult. The layer also defines the interface between theory and hardware: a trained model is translated into phases, couplings, delays, feedback gains, measurement settings and readout weights, while loss, phase drift, detector bandwidth and calibration overhead are fed back into the network model.

\subsubsection{Reference reservoir and matched-resource comparisons}
\label{sec:network}

\paragraph{Network model.} The reference network couples $N$ copies of the neuron of Section~\ref{sec:model}. The neuron modes $a_i$ are coupled optically through a passive linear term $\sum_{ij} J_{ij} a_i^\dagger a_j$, with $J$ Hermitian, and the memristive states are coupled through the measured records,
\begin{equation}
x^{(i)}_{k+1} = \lambda_x x^{(i)}_k + (1-\lambda_x)\,G\Bigl(\sum_j K_{ij}\,n^{(j)}_k\Bigr),
\label{eq:network}
\end{equation}
with $n^{(j)}_k$ defined as in Section~\ref{sec:model}. The state $x^{(i)}$ sets the actuator of cell $i$, so $K_{ij}$ is indexed by destination actuator $i$ and source record $j$. The reference uses nonnegative $K_{ij}$. Signed weights require the same explicit input clipping, or a separately bounded signed-input map, in both the model and controller; $q/(1+q)$ is not bounded on the whole real line. The matrices $J$ and $K$ are the optical and classical feedback graphs of Section~\ref{sec:architectures}. A diagonal $K$, in the reference the identity matrix, gives local feedback: it removes record-mediated coupling between cells while keeping optical mixing; setting $J = 0$ does the reverse. For the directed ring of Figure~\ref{fig:tile}a, $K_{i+1,i} = 1$ with cyclic wraparound and all other entries are zero, so the record of cell $i$ is the state of actuator $i+1$. Indices are read modulo $N$: the record of cell $N$ sets actuator 1. This shift is applied once, in $K$; no separate permutation maps records to actuators. Section~\ref{sec:validation} describes the same ring from the source side, where the records that cell $i$ computes from its own monitor set the next cell. The Hermitian $J$ describes coupled resonators (Route~B); for a tile of travelling-wave PQMs (Route~A), the optical graph is instead the scattering matrix of the routing network. For a first tile, $N$ between four and eight is a proposed size.

\paragraph{Features and readout.} The linear-counting reference uses efficiency-corrected emitted fluxes $\mathbf{f}^{(1)}_k = (n^{(1)}_k,\dots,n^{(N)}_k)$. For the pair test, a fixed detector gate in each bin instead records counts $N_i$ and the sample means $\langle N_i N_j\rangle$ ($i < j$), with $\langle N_i(N_i-1)\rangle$ where number resolution is available. On/off receivers use click indicators $X_i \in \{0,1\}$ and empirical $\langle X_i X_j\rangle$, with their calibrated measurement model~\cite{Sperling2012}. These are additional features, not free observations. Gates, coincidence windows, efficiencies and any accidental correction are fixed across conditions. Matched first-order input moments in passive optics can yield identical mean intensities despite different joint statistics; mean-only deterministic feedback then need not distinguish the pairs.

Sampling $V$ subintervals supplies up to $NV$ first-order features, plus any declared joint features~\cite{Appeltant2011}. They are distinct when the input, evolution or measurement changes; repeated sampling of the same stationary preparation mainly improves precision. Detector outputs are not all independent features: equal inputs and identical cells give equal ideal first-order means at the two ports, and finite counting noise can make duplicate columns appear independent. For a symmetric two-cell test with four subintervals, the eight mean counts supply at most four independent ideal features, and one joint-count feature can add at most one further direction. We report the singular values of the centred feature matrix and compare them with the variation across repeated acquisitions. A linear readout $\hat{y}_k = W\mathbf{f}_k$ uses ridge regression with training-only scaling and later validation. Washout is measured under the actual driven feedback protocol across several initial states or trajectory distributions, because feedback can slow convergence or create multiple stable states~\cite{Jaeger2001}.

\paragraph{Sampling and measurement back-action.} For independent repetitions with finite variance, standard errors of means scale as $S^{-1/2}$; correlated and rare joint events require their own uncertainty estimates. In Route~A, each trial uses a fresh input and detection leaves the stored classical record intact. In Route~B, increasing monitored outcoupling changes the retained state and loss, whereas improving detector efficiency at fixed coupling does not add optical loss. Ensemble estimation may require replaying the complete history; resetting memory before every sample would test a different process~\cite{Mujal2023}.

\paragraph{Matched-resource rule.} Comparisons use the same number and type of readout features, readout training and regularization search, hyperparameter budget, chronological splits and training-only normalization. The primary optical comparison fixes incident preparations per prediction; heralds, accepted events and success probabilities are reported separately. An accepted-event-matched diagnostic is additional and includes its extra incident, time and energy costs. Acquisition and system energy follow Eq.~\eqref{eq:energy}. Classical baselines are evaluated both with matched feature/search budgets and fully tuned. The former reduces resource confounds but does not replace mechanism-specific controls; the latter tests practical competitiveness.

\paragraph{Training beyond the readout.} The memristive update of Eq.~\eqref{eq:network} is a fixed local rule. A second stage tunes a few physical parameters, such as $\tau_x$, $\gamma_1$ and the actuator bias, by gradient-free search or by physics-aware training, in which the hardware performs the forward pass and a differentiable digital model supplies the gradients~\cite{Wright2022}. Training $J$ and $K$ directly follows once the mapping from model parameters to hardware controls has been validated.

\paragraph{Classical simulation boundary.} With initially coherent inputs, passive linear evolution and deterministic expected-record feedback, the state remains a product of coherent states. A trajectory description also handles sampled coherent-state records. For exactly $n$ indistinguishable photons in $M$ modes, the Fock dimension is $\binom{M+n-1}{n}$; with at most $n_{\max}$ simultaneous excitations it is $\binom{M+n_{\max}}{n_{\max}}$. Both grow polynomially with $M$ at fixed cutoff. Sequential inputs can accumulate, so the cutoff covers retained excitation. These state-space counts do not establish computational advantage; a small two-photon comparison remains a tractable resource test.

\subsection{Layer 3: scalable architecture, hardware and manufacturing}
\label{sec:layer3}

The reference architecture is a small, shallow optical circuit with local measurement feedback and a trained classical readout. Development proceeds from a calibrated PQM cell to a network tile and then a packaged system, with optical ports, persistent states, acquisition schedules and loss specified at each level. Coherent recurrence (Route~B) and nonvolatile materials are added when they address a computational or engineering need. Platform choice, manufacturing and calibration are treated in Appendices~\ref{app:platforms}--\ref{app:control}.

\subsubsection{Conductance-inspired neuron primitive}
\label{sec:primitive}

\begin{figure}
\centering
\includegraphics[width=\textwidth]{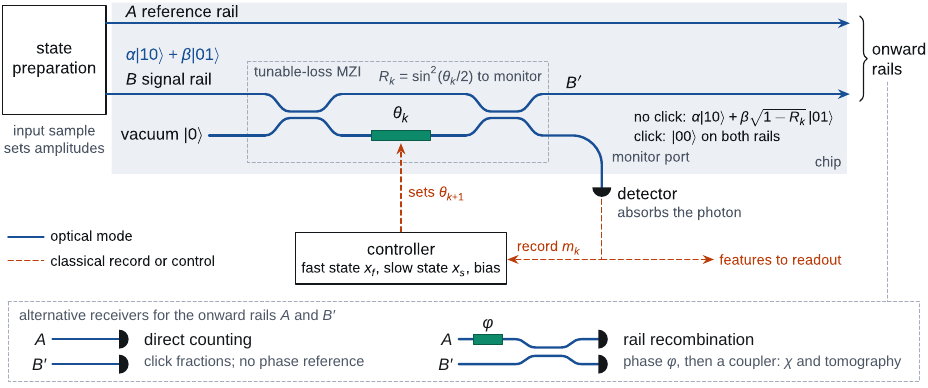}
\caption{Proposed dual-rail PQM using the tunable-loss principle~\cite{Sanz2018,Spagnolo2022}. Rail A bypasses the MZI; rail B mixes with vacuum. The absorbing monitor supplies a classical record, not an optical return. The no-click vector shown is unnormalized and assumes ideal detection and no excess loss. Inefficiency adds vacuum as described in Section~\ref{sec:primitive}. The lower strip shows two alternative receivers for the onward rails: direct counting, and recombination of the rails after a phase shift $\varphi$, which $\chi$ and tomography require. The environmental task of Section~\ref{sec:validation} uses direct counting, and rail $B'$ supplies a second click fraction. Optical paths are solid; record/control links are dashed. Schematic, not to scale.}
\label{fig:pqm}
\end{figure}

Conductance-based models motivate integration, fast activation, slower recovery and leakage~\cite{HodgkinHuxley1952}; quantized Hodgkin--Huxley circuits and a canonically quantized memristive LIF circuit provide theoretical examples~\cite{Brand2026,GonzalezRaya2019,GonzalezRaya2020}. Here, conductance-inspired means that internal states regulate an optical response on different timescales. The cell in Figure~\ref{fig:pqm} works in four steps.

\paragraph{Input preparation.} A classical sample sets a preparation phase or path population. One photon is shared between a reference rail $A$ and a signal rail $B$; coherent light provides a control on the same circuit, and a CV implementation needs its own state preparation and quadrature-sensitive receiver.

\paragraph{Optical transformation.} Rail $A$ bypasses the tunable-loss element. Rail $B$ and an auxiliary vacuum mode enter an MZI. For balanced couplers and the chosen port convention~\cite{Sanz2018,Spagnolo2022},
\begin{equation}
R_k = \sin^2(\theta_k/2), \qquad \langle n_{B,\mathrm{out}}\rangle_k = (1-R_k)\,\langle n_{B,\mathrm{in}}\rangle_k,
\label{eq:mzi}
\end{equation}
where $R_k$ is the power fraction sent to the monitor and $\theta_k$ the controlled phase. The same relation holds for classical mean intensities. Unequal couplers, excess loss and wavelength dependence require the complex scattering response of the circuit~\cite{Bogaerts2020}.

\paragraph{Measurement and onward output.} For ideal detection, no excess loss and input $\alpha\ket{10} + \beta\ket{01}$, no click leaves the unnormalized state $\alpha\ket{10} + \beta\sqrt{1-R_k}\,\ket{01}$, up to calibrated phases, with probability $|\alpha|^2 + (1-R_k)|\beta|^2$. A click leaves vacuum in the onward rails. With monitor efficiency $\eta$ and no other loss, the unnormalized no-click density operator also contains $(1-\eta)R_k|\beta|^2\ket{00}\bra{00}$. It must be normalized by its trace. For a photon on rail $B$ at $R_k = 0.9$ and $\eta = 0.9$, the no-click state then keeps the photon with weight $0.10/(0.10+0.09) \approx 0.53$, even with no other loss; a calibrated model can still predict that mixed state accurately. The model-agreement target is therefore the calibrated, loss-inclusive no-click state, with the same conditioning event and detector model, including vacuum. Fidelity to the ideal no-click state is reported separately, as are any additional surviving-photon postselection and its probability. Published PQMs characterize conditional fidelities and purities~\cite{Spagnolo2022,DiMicco2025}. Useful transfer is qualified over six dual-rail inputs $\ket{10}$, $\ket{01}$ and $(\ket{10}\pm\ket{01})/\sqrt{2}$, $(\ket{10} \pm i\ket{01})/\sqrt{2}$. Full-sector fidelity is accompanied by phase-sensitive tomography and two transfer measures. The first is the unconditional one-photon output probability $P_1$, whose ideal value is $|\alpha|^2 + (1-R_k)|\beta|^2$. The second is the normalized coherence $\chi = |\rho_{10,01}|/\sqrt{\rho_{10,10}\,\rho_{01,01}}$ of the onward one-photon sector for the four superposition inputs. It is measured with the same conditioning and at the same calibration plane as its target, and it is one for the ideal no-click state. A fixed, deterministic attenuation of either rail leaves it at one, provided neither rail population vanishes. Unrecorded fluctuations of the attenuation can lower it without phase noise, but only by changing the amplitude ratio of the two rails. So can mode-dependent filtering that leaves which-rail information in unobserved modes. Both enter the calibrated model of the mixed state. At the proposed settings $R_k = 0.1$, 0.5 and 0.9, the cell must reach at least half of the ideal $P_1$ and $\chi \ge 0.9$. For the four superposition inputs, the smallest ideal rail population at these settings is 0.05, and its uncertainty is propagated into $\chi$. Direct counting on rails $A$ and $B'$ gives $P_1$ and the rail populations, whereas $\chi$ and tomography require phase-sensitive recombination of the rails (Figure~\ref{fig:pqm}). A nearly-vacuum target alone cannot qualify the cell.

If $\theta_k$ is applied in one arm only, rail $B'$ also acquires a phase $\theta_k/2$ relative to rail $A$: 0.32, 0.79 and 1.25\,rad at $R_k = 0.1$, 0.5 and 0.9. Direct counting does not see it. Recombination and onward interference do, so the arms are driven in push-pull or the recombination phase $\varphi$ is reprogrammed with each update; the remainder belongs to the calibrated phases. A group-delay difference between the rails leaves which-rail information in the arrival time, so the bypass rail is delay-matched to the MZI path: for a Gaussian spectrum of 1\,nm full width at half maximum at 1550\,nm, $\chi \ge 0.9$ allows about 0.28\,mm of path difference at a group index of 1.46, and proportionally more for narrower spectra. This tolerance scales as $c/(n_g\Delta\nu)$ with the bandwidth $\Delta\nu$, about 125\,GHz here, as for parametric down-conversion behind a 1-nm filter; a 10-GHz source allows about 3.5\,mm. Both lengths are far above the micrometre-scale accuracy of waveguide layout. Under ideal direct counting the click probabilities are $|\alpha|^2$ on rail $A$, $(1-R_k)|\beta|^2$ on rail $B'$ and $R_k|\beta|^2$ at the monitor. The first is independent of $\theta_k$ and the three sum to one, so the two fractions read out in Section~\ref{sec:validation} also carry the memoryless input term $|\beta|^2$.

\paragraph{State update.} Detector records update bounded fast and slow controller variables that set the next optical transformation; a persistent bias may be stored separately. Excitability, reset, refractory suppression and adaptation require an explicit event rule and verified closed-loop dynamics. Appendix~\ref{app:functions} lists each function with its implementation and required test.

\subsubsection{Compact models and engineered memory}
\label{sec:compact}

A compact model must preserve both the outcome and the optical state that remains after measurement. A quantum instrument provides that interface~\cite{Chiribella2009}:
\begin{equation}
\tilde{\rho}^{\mathrm{out}}_{k,m} = \mathcal{I}^{(x_k,u_k)}_m\bigl(\rho^{\mathrm{in}}_k\bigr), \qquad p_k(m) = \Tr\tilde{\rho}^{\mathrm{out}}_{k,m}.
\label{eq:instrument}
\end{equation}
Each $\mathcal{I}_m$ is completely positive and trace-nonincreasing, and their sum is trace-preserving. For $p_k(m) > 0$, $\rho^{\mathrm{out}}_{k|m} = \tilde{\rho}^{\mathrm{out}}_{k,m}/p_k(m)$ and the controller applies $x_{k+1} = F(x_k,u_k,m)$. No-click outcomes, vacuum, background and detector response belong in the instrument. Detected and missed monitor events are kept apart: a detected photon gives the click outcome, whereas a photon that reaches the monitor undetected contributes to the no-click element and leaves vacuum in the onward rails. A windowed update holds the optical setting fixed over the acquisition batch while repeated trials produce $\mathbf{m}_k = (m_{k,1},\dots,m_{k,S})$ and uses a declared statistic of that record. That statistic is either a count rate, as in Eq.~\eqref{eq:update}, or a click fraction per trial, as in the environmental task of Section~\ref{sec:validation}; the two need separately calibrated controller maps. With retained modes, operations act sequentially on the joint state, and independent ensemble trials replay its complete preparation and history.

A first-order controller follows from relaxation. Holding a bounded drive $G_j(v_k)$ constant for $T_{\mathrm{update}}$, integrating $\dot{x}^{(j)} = [G_j(v_k) - x^{(j)}]/\tau_j$ gives
\begin{equation}
x^{(j)}_{k+1} = \lambda_j x^{(j)}_k + (1-\lambda_j)\,G_j(v_k), \qquad \lambda_j = e^{-T_{\mathrm{update}}/\tau_j}, \qquad j \in \{f,s\}.
\label{eq:controller}
\end{equation}
The scalar controller of Eq.~\eqref{eq:update} is the slow-state case alone. The drive $v_k$ contains only available inputs and completed measurements. For $0 < \lambda_f < \lambda_s < 1$, the slow variable retains the record longer. Selimović et al.\ compare finite and exponential moving averages, $R_t = R_{t-1} + (p_{t-1} - R_{t-1})/m$, corresponding to $\lambda = 1-1/m$~\cite{Selimovic2026}. The coupled PQMs use a finite window for hysteresis and exponential updates with $M_1 = 3$, $M_2 = 4$ for NARMA~\cite{Baldazzi2026}. These are geometric retention factors, not hard cutoffs after three or four samples.

The actuator uses $\theta_k = \theta_{\mathrm{bias}} + w_f x^{(f)}_k + w_s x^{(s)}_k$ within a calibrated range, with saturation, signs and delay specified because the MZI slope changes with operating point. A stability sweep accompanies the compact model. Complex transfer, detection statistics, retention, latency, drift and saturation are fitted to measurements and validated on held-out sequences. Controller-only, reset and auxiliary-free comparisons then test distinct mechanisms.

\subsubsection{Network architectures and interconnections}
\label{sec:architectures}

\begin{figure}
\centering
\includegraphics[width=\textwidth]{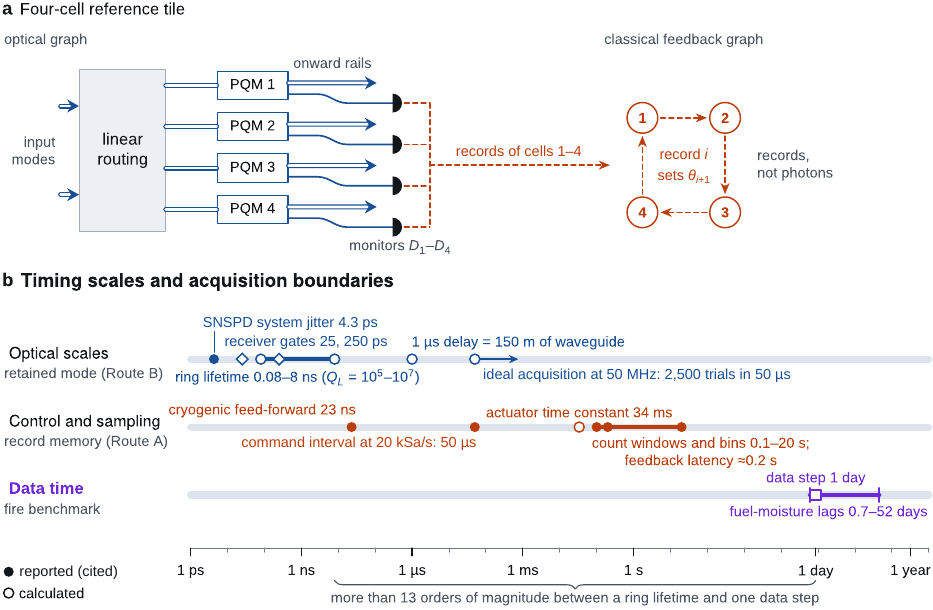}
\caption{Four-cell tile and timing scales. The optical routing graph differs from the classical record graph, shown as a ring; in the indexing of Eq.~\eqref{eq:network}, the record of cell $i$ is the state of actuator $i+1$. Timing markers show apparatus-specific examples: superconducting nanowire single-photon detector (SNSPD) system jitter~\cite{Korzh2020}, cryogenic feed-forward~\cite{Thiele2025}, PQM command/filter/exposure/bin and feedback times~\cite{Spagnolo2022,Baldazzi2026,DiMicco2025}, and calculated ring storage, delay, receiver-gate and sampling examples. The 25-ps and 250-ps receiver gates are quarter-bin subintervals of 100-ps and 1-ns bins. The reported command interval is the reciprocal of the 20-kSa/s sampling rate; the 34-ms response is a first-order interpretation of a 4.62-Hz cutoff. The 2,500-trial, 50-MHz acquisition is an ideal estimator example, not a ring lifetime or universal step; its duration equals the command interval only by coincidence. The one-day benchmark step is a design choice; moisture-code lags are domain references~\cite{VanWagner1987}. Timing lanes group quantities, not interchangeable clocks.}
\label{fig:tile}
\end{figure}

A PQM network has two connection graphs (Figure~\ref{fig:tile}a). The optical graph routes quantum modes and determines interference, delay and loss. The classical feedback graph routes measurement records and controller states to actuators. A crossed electronic link changes the optical transformation applied to later inputs but does not carry light, so the two graphs can have different connectivity and are counted separately~\cite{Baldazzi2026}. A numerical study proposed PQM networks in which each cell also uses the measured photon-number history of one neighbouring cell, in a directed ring. It reported a larger hysteresis area of the quantum coherence, for memory windows longer than half the input oscillation period, and better three-class Fashion-MNIST classification~\cite{Lim2026}. The graph $K$ represents analogous connectivity, but their finite-history transmission multiplied by a sigmoidal gate differs from Eq.~\eqref{eq:network}; reproducing it requires its history variables and update law. The reference tile combines four PQMs, shallow optical mixing and sparse feedback. Each cell exposes two onward rails and a monitored port, and the preparation protocol states whether cells are driven in separate trials or share a multiphoton input. For $N$ cells with fixed mean feedback degree $d$, there are $O(dN)$ directed electronic links. Detector and preparation requirements depend in addition on whether the cells share optical routing or are driven independently. In reservoir operation, internal couplings remain fixed or are slowly tuned while a readout is trained on measured features; calibration, operating-point selection and stability tests remain necessary~\cite{Vandoorne2014,Appeltant2011}. Interferometer scaling, multiplexing and architecture trade-offs are given in Appendix~\ref{app:scaling}. The unnumbered table below lists the resources of the independent-input configuration.

\begin{table}[H]
\caption*{Resources of the independent-input tile. The example assumes one directed record link per cell, two records, two onward rails and three separately detected outputs per cell.}
\tablesetup
\begin{tabularx}{\textwidth}{@{}L{1.3cm}L{2.2cm}L{2.5cm}L{2.3cm}L{3.3cm}Y@{}}
\toprule
\textbf{Cells} & \textbf{Record links} & \textbf{Stored values} & \textbf{Onward rails} & \textbf{Detector channels}$^{a}$ & \textbf{Serial time}$^{b}$\\
\midrule
4 & 4 & 8 & 8 & 12 & 200\,\us\\
8 & 8 & 16 & 16 & 24 & 400\,\us\\
16 & 16 & 32 & 32 & 48 & 800\,\us\\
\bottomrule
\end{tabularx}

\vspace{3pt}
{\footnotesize $^{a}$\,Fully parallel monitoring of rails $A$ and $B'$ and of the monitor port. Reusing detectors reduces the channel count and changes the timing. $^{b}$\,Serial acquisition with no overhead, at 2,500 usable trials per cell and 50\,MHz. Stored values are per input stream. The 16-cell row is an extrapolation.\par}
\end{table}

For each layout, optical depth, worst path loss, slowest settling time and usable yield are also reported. Heat flow between thermo-optic actuators on one die is a third, unintended path: the phase of one cell then also depends on the records that drive its neighbours, a coupling that is not in $K$ and has its own time constant. The response matrix of Eq.~\eqref{eq:thermal} is therefore measured for the whole tile and used to pre-compensate the commands, and thermal isolation structures, as in the integrated PQM~\cite{Spagnolo2022}, reduce the coupling at its source. The residual is reported with the diagonal-$K$ control of Section~\ref{sec:network}, and the settling time includes the cross-response. The four-cell measurements are used to judge whether a larger tile is practical.

\subsubsection{Record-mediated and retained-state operation}
\label{sec:routes}

Route~A stores a classical record and acts on later, fresh inputs; no photon waits through the controller interval. It is described by the quantum instrument of Eq.~\eqref{eq:instrument} and, for $g = 0$, shares the loss channel of Eq.~\eqref{eq:channel} with the neuron model. Route~B retains an optical or auxiliary quantum state between interactions, through coherent return or through measurement-based feed-forward on a separately retained state~\cite{PichlerZoller2016,Thiele2025}. The coupled-ring cell of Figure~\ref{fig:codesign}b is the reference Route~B design, and its parameters $g$, $\kappa$, $\gamma_m(x)$ and $\gamma_u$ are calibrated against the rings and the interaction interval actually used. For the reference ring lifetimes and batch schedule, Route~B memory acts within an optical trial, while Route~A memory acts across updates. The optical trial period, the controller update interval and the data-sampling interval are separate specifications (Figure~\ref{fig:tile}b). The 50-\us{} command interval of the integrated PQM follows from its 20-kSa/s rate, and the ideal 50-\us{} acquisition from 2,500 trials at 50\,MHz. The two have different origins, and neither determines when the next setting is stable. For a serial update, acquisition and the remaining detection, processing, link, drive and settling delays are each counted once. Appendix~\ref{app:timing} gives the update-time bound, the storage lifetime of a retained mode and the photon budget of a serial path. Two numbers from it set the scale: a ring with $Q_L = 10^6$ at 1550\,nm keeps only about 30\% of a stored photon after 1\,ns, and eight stages, each with 90\% transmission apart from a 10\% monitor tap, pass about 18.5\% of the light; storage survival and efficient loading of a short pulse are separate specifications (Appendix~\ref{app:timing}).

The practical sequence is a calibrated record-feedback MZI cell, then a sparse four-cell tile. Fast electro-optic actuation is added only when counting no longer dominates the cycle. Retained-mode hardware is a separate development track: bright-pulse transfer and loss measurements first, single-photon channel tests next, and pair-input tasks after preparation, reset and acquisition are feasible. This avoids requiring a high-$Q$ ring, an ultrafast reset, indistinguishable sources and a complete cryogenic controller to work simultaneously in the first prototype. The measurements in the unnumbered table below complete each stage of the retained-mode track.

\begin{table}[H]
\captionsetup{singlelinecheck=false}
\caption*{Measurements that complete each stage of the retained-mode track.}
\tablesetup
\begin{tabularx}{\textwidth}{@{}L{2.6cm}Y@{}}
\toprule
\textbf{Stage} & \textbf{Measurement before proceeding}\\
\midrule
Bright pulses & Fit the complex transfer, linewidths and detunings. Verify the transient response on unused pulse sequences and measure selective reset.\\
Single photons & Measure loading, loss and time-resolved monitor counts. Repeat the isolated-cell revival test before interpreting a coupled pair.\\
Photon pairs & Measure the delivered pair rate, multipair events and timing overlap. Check both distinguishability settings with one input at a time.\\
\bottomrule
\end{tabularx}
\end{table}

The pair stage also needs a budget check. A joint probability of $10^{-7}$ gives 20 expected events in $2 \times 10^8$ trials. With independent 50\% loss per photon, five events remain on average. The distribution across scored bins is reported.

\subsubsection{Resource accounting and hardware validation}
\label{sec:resources}

Expressive power is assessed at the measured output. A single photon in $M$ modes permits a direct $M$-dimensional calculation; efficient simulation is not a test of whether its optical statistics are classical. Gaussian preparations, operations and quadrature measurements have efficient descriptions~\cite{Bartlett2002}; photon counting is outside that particular Gaussian-measurement restriction; this alone does not imply computational hardness. At a declared electrical system boundary, energy per inference is
\begin{equation}
\begin{aligned}
E_{\mathrm{inf}} &= \frac{1}{N_{\mathrm{inf}}}\int_0^{T_{\mathrm{run}}} P_{\mathrm{total}}(t)\,\dd t,\\
P_{\mathrm{total}} &= P_{\mathrm{source}} + P_{\mathrm{drive}} + P_{\mathrm{detect/control}} + P_{\mathrm{host}} + P_{\mathrm{thermal/cooling}},
\end{aligned}
\label{eq:energy}
\end{equation}
where $N_{\mathrm{inf}}$ counts completed, valid inferences over the run. Failed preparations, rejected events and material writes are counted once; training and calibration are reported separately or explicitly amortized. A partial boundary can mislead: the abstract of a recent preprint reports zero computational power with its phase shifters unpowered, while its body notes that this figure leaves out the rest of the system~\cite{WangQRC2026}. With cryogenic detectors the cooling term can dominate; at one inference per grid cell per day the energy per inference is then set by idle power, so the cooling share is measured or allocated rather than assumed. Rapid replay is the principal throughput comparison here; low-duty-cycle operation is also compared at the full system boundary, with idle power and shared cooling allocated explicitly.

Validation proceeds from cells to coupled cells and then a tile. It first tests history-dependent transfer, quantum-state quality and total throughput, then delayed-input reconstruction and a fully specified temporal benchmark, whose definition includes target equation, normalization and prediction horizon~\cite{Selimovic2026,Baldazzi2026}, before environmental data. Ablations target one proposed memory mechanism at a time through the distinct interventions of Table~\ref{tab:controls}: controller-memory-off clamps or resets the stored states, and retained optical modes are bypassed or reset separately. Each intervention also changes gain, preparation or noise, and these changes are reported. Setting $\lambda_j = 0$ leaves memory elsewhere in the system; a Markovian quantum control needs an explicit memoryless environment or intervention protocol~\cite{Pollock2018,GiarmatziCosta2021}.

\paragraph{Quantum controls.} With vacuum in the other input modes, a guaranteed photon entering mode $i$ clicks detector $j$ with probability $p_j = \eta_j|U_{ji}|^2$. A coherent pulse of mean one is mean matched to that photon, but is not weak light. The weak-flux, mean-matched comparison instead uses $\rho_\mu = (1-\mu)\ket{0}\bra{0}+\mu\ket{1}\bra{1}$ and coherent light of mean $\mu \ll 1$. Their click probabilities are $\mu p_j$ and $1-e^{-\mu p_j} = \mu p_j - \mu^2 p_j^2/2 + O(\mu^3)$~\cite{Sperling2012}. The normalized threshold-click patterns agree only in the leading weak-flux limit, whereas ideal number-count means are exactly proportional. At finite $\mu$, threshold saturation can change even the normalized pattern. This restricted agreement does not establish physical classicality. The click probability of one on/off detector at a single fixed efficiency is insufficient on its own to establish nonclassicality. Controlled attenuation provides additional measurement settings~\cite{Kovtoniuk2026}. A fixed splitter followed by two such detectors can instead reveal nonclassicality through their joint click statistics~\cite{Fiurasek2024}. These are different tests from a task-performance advantage.

The selected pair control compares indistinguishable and distinguishable photons with matched preparation, loss and timing, using the same joint features and incident-resource budget (Section~\ref{sec:network}). Ref.~\cite{DiBartolo2026} motivates this experiment. The controller statistic is fixed too: bunching changes threshold clicks, and even number-resolved records with the same mean can give different nonlinear updates. For one photon in each input of a balanced splitter, the mean at either output is one in both conditions, but its variance is one for indistinguishable and one half for distinguishable photons. Finite records can therefore transmit differences through $\mathbb{E}[G(n_k)]$. A saved actuator schedule tests feature changes conditional on that schedule. It changes the intervention, so a closed-loop difference cannot be decomposed by simple subtraction of this result. Controller clamps and auxiliary resets are complementary tests. Exact few-photon simulation verifies each quantum condition; coherent light provides a separate physical control. Incident pulses, heralds, accepted events and wall-clock cost remain visible. A statistically supported improvement for indistinguishable pairs supports a contribution from the selected interference resource; it establishes neither quantum memory nor computational advantage.

\paragraph{Sign convention.} We orient paired differences so that a positive value favours the proposed method. For a claim of benefit, ``confidence interval excluding zero'' means that the entire interval lies above zero. We assess any minimum effect size separately.

\subsection{Layer 4: application validation}
\label{sec:validation}

The fourth layer evaluates temporal processing on two clocks. A retrospective active-fire benchmark tests Route~A's record memory against classical models of the same available history. A fast-input experiment tests Route~B. Neither experiment presupposes a positive quantum contribution. The values below are proposed reference configurations, not measured performance.

\paragraph{Environmental benchmark.} The target is a new satellite active-fire event within the next one to three days, not ignition time. Inputs combine detections from NASA's Fire Information for Resource Management System (FIRMS)~\cite{FIRMS2026} with ERA5-Land weather and soil variables~\cite{MunozSabater2021}. The reference keeps one sensor: the Visible Infrared Imaging Radiometer Suite (VIIRS) on Suomi NPP (S-NPP), product VNP14IMG Collection~2, from 20 January 2012 through 2025 on a $0.1^\circ$ grid. This avoids silently changing detection opportunity as satellites are added. The S-NPP record is now closed: NOAA stopped distributing S-NPP data to users at 15:40 UTC on 2 November 2026, the time given in its final notice, and NASA states that the historical record remains available~\cite{FIRMS2026}. Operational use would need VIIRS on NOAA-21 (VJ214IMG, primary) or NOAA-20 (VJ114IMG, secondary) and a cross-sensor check~\cite{FIRMS2026,Schroeder2025}. Observation is read from the Level-2 fire mask. A pixel counts as observed land if it is classed as land (class~5) or fire (classes 7--9). Unprocessed, bow-tie-deleted, sun-glint, water and cloud pixels (classes 0--4) do not count. Unclassified pixels (class~6), whose analysis could not be completed for lack of background information, do not count either. Sun-glint pixels are processed, but with reduced algorithm performance. Excluding both is a conservative protocol choice, since either may contain an undetected fire. Absence from a detection list is not a negative observation~\cite{Schroeder2025}.

Nominal- and high-confidence detections are assigned to events online, in order of acquisition time, then of scan line and sample within the granule. A detection joins an event if it lies within 1\,km of a detection that the event gained in the same overpass or in the preceding 24\,h. If several events qualify, it joins the one that started first; a remaining tie goes to the nearest detection, and a last tie to the event created first. Otherwise it starts a new event. Events are never merged, so their starts are immutable. The assignment runs once over the whole record, before the data are split, and an event that continues across a period boundary keeps its start.

The label has one spatial domain, $A_c$: grid cell $c$ with its exterior 1-km buffer. Observation follows the same domain. In an overpass, the cell or the buffer is observed if observed land covers at least 80\% of its land area in a static land mask; this threshold is proposed. A day is observed for $A_c$ if some overpass observes both the cell and the buffer. A grid-cell day $(c,D)$ is eligible if $A_c$ was observed on every day from $D{-}6$ to $D{+}3$ and had no detection of any confidence on days $D{-}6$ to $D$. The label is $Y(c,D) = 1$ if at least one event starts in $A_c$ on a target day, $D{+}1$ to $D{+}3$, and $Y(c,D) = 0$ if $A_c$ has no detection on the target days. A day with detections in $A_c$ on the target days but no event start there, such as low-confidence detections or fire spreading in from outside, is also ineligible. The observation rule is the same for both classes. Meeting it does not show that no fire burned: up to a fifth of the cell and of the buffer can be unobserved, and small or cool fires can escape detection. Fitting, threshold selection and all scores use this label, on eligible days only. An event that starts within 1\,km of a cell boundary labels each adjoining cell; event-level results count it once. Ineligible days are unscored but remain on the time axis. These are benchmark choices, not NASA product rules. Exclusion rates and the sensitivity to the threshold and to day-only or night-only observation are reported.

At 00:00 UTC of day $D{+}1$, forecasts use information through day $D$. Training, validation and test periods are 2012--2019, 2020--2021 and 2022--2025, with horizon-crossing targets purged. The proposed region is western Iberia, 36--44$^\circ$N and 10--6$^\circ$W. Spatial holdouts are drawn with a fixed seed: one $1^\circ \times 1^\circ$ test block per $2^\circ$ latitude band, chosen among blocks with at least 50 land grid cells. This gives four test blocks of 50 to 100 land grid cells each. A $0.2^\circ$ buffer around each block is excluded from training, validation and scoring. Geographic transfer excludes held-out labels from fitting and climatology; forecasting at historically observed locations is a separately labelled test. An alert issued at 00:00 UTC of day $D{+}1$ for grid cell $c$ is true if $Y(c,D) = 1$ and false if $Y(c,D) = 0$. For each model, the alert threshold is the lowest that gives at most one false alert per 30 eligible grid-cell days on validation data; it is then frozen. Average precision (AP), test recall and the realized false-alert rate at that threshold, lead time, coverage, acquisition, latency and system energy are reported. Lead time is the number of days from the first true alert, in any cell whose domain contains the event start, to the first detection of the event. AP is the recall-increment-weighted precision, not the trapezoidal area under the precision--recall curve. Reanalysis makes this a retrospective test, not proof of operational forecasting. Eligibility is known only after the target days; scores describe eligible days.

The device side is proposed as follows. Seven daily inputs per grid cell enter: 2-m temperature, 2-m dewpoint, 10-m wind speed (from its two horizontal components) and layer-1 volumetric soil water at 12:00 UTC, which is within an hour of local standard noon in the region; precipitation accumulated over the UTC day; $\ln(1+n)$, where $n$ is the number of nominal- and high-confidence detections in the grid cell that day; and a missing-data flag. The proposed weather source is the original ERA5-Land hourly dataset (CDS identifier \texttt{reanalysis-era5-land}). There, precipitation accumulates from 00:00 UTC, so the daily total is the value at 00:00 UTC of the next day. In de-accumulated versions, such as the ARCO time-series product, the same total is the sum of the 24 hourly values that end at that time. Weather inputs come from a gap-free reanalysis, so only the detection input can be missing. On a day when no overpass observes the cell, the flag is one and the detection input takes its training mean; otherwise the flag is zero. Baselines that use the detection input receive the same value and flag. The six continuous inputs are standardized with training-period statistics and clipped to $[-3,3]$, and the flag stays 0 or 1, giving $z_{jk}$ for input $j$ on day $k$. PQM cell $i$ of a four-cell record-feedback tile prepares $\sqrt{1-a_{ik}}\,\ket{10} + \sqrt{a_{ik}}\,\ket{01}$, with $a_{ik} = 1/[1+\exp(-\sum_j W_{ij} z_{jk})]$. The fixed $4 \times 7$ matrix $W$ has entries drawn uniformly from $[-1,1]$ under a fixed seed. Each PQM cell updates a fast and a slow record from its own monitor click fraction, using Eq.~\eqref{eq:controller} with $G_f = G_s$ the identity, $\tau_f = 2$ days and $\tau_s = 14$ days of data time. Following the ring of Figure~\ref{fig:tile}a, these records set the phase of the next PQM cell through $\theta = \pi/2 + (\pi/4)(x_f - x_s)$. Each update uses 2,500 trials per grid-cell day, and the records are stored separately for each grid cell. They advance on every day, scored or not. In this task each cell is driven in its own trials, no light passes between cells, and both onward rails end in detectors. An $L_2$-regularized logistic readout uses an intercept and eight click fractions. For each cell these are the fraction of trials with a monitor click and the fraction with a click on rail $B'$, both over all of the cell's trials on that grid-cell day, with or without a click. Their ideal values are $a_{ik}R_{ik}$ and $a_{ik}(1-R_{ik})$, with $R_{ik} = \sin^2(\theta_{ik}/2)$. Counts on rail $A$ serve calibration; a summed onward fraction would only complement the monitor fraction. Such counting does not sense the coherence between the rails, which suffices for a test of record memory. The two fractions of a cell share trials, so the calibrated model keeps their covariance. The data manifest has not yet been run. Larger regions are attempted only after measured replay cost is known: $10^7$ grid-cell days at 2,500 usable trials and 50\,MHz require 500\,s for one channel, or 2,000\,s for four serialized PQM cells. Source failures, control, transfer and training add to that ideal acquisition time.

\paragraph{Fast benchmark for Route B.} The reference compares coherent and single-photon inputs, then indistinguishable and distinguishable pairs in two coupled cells. Rates are expressed in units of $\kappa$: $g = 0.5$, $\gamma_u = 0.05$, $\gamma_m(x) = 0.05 + 0.40x$, zero detunings, and $x = 0.5$ throughout every optical trial. The proposed split of $\gamma_u$ is $\gamma_{\mathrm{bus}} = 0.04$ and $\gamma_{\mathrm{int}} = 0.01$. The split matters: at fixed total damping, single-count probabilities at the monitor scale with $\gamma_{\mathrm{bus}}$, and two-input coincidences with the product of the two bus rates. The record update is off. Each trial starts from vacuum and has $B = 20$ bins of duration $1/\kappa$. The pair extension uses two identical cells with $J_{12} = 0.25$ and one photon in each bus, both encoded with the same symbols. Preparation, optical reset and the interval between trials are separate from these bin widths. The proposed reset between trials is passive: a wait of $20/\kappa$ after the last bin leaves less than $2 \times 10^{-5}$ of any stored excitation. As an illustrative clock, $1/\kappa = 1$\,ns at 1550\,nm gives 1-ns bins and $Q_L \simeq 1.2 \times 10^6$ for ring $b$ and $4.1 \times 10^6$ for ring $a$. The intrinsic rate $\gamma_{\mathrm{int}} = 0.01\kappa$ then needs an intrinsic $Q$ near $1.2 \times 10^8$, about eight times the best value reported for the thin-core rings of Ref.~\cite{Bose2024}. A tenfold faster clock brings every $Q$ within that range but needs 100-ps bins.

To prevent the source from encoding future inputs into earlier bins, its normalized envelope is fixed before data arrive. We take a flat envelope, $f_0(t) = 1/\sqrt{BT_{\mathrm{bin}}}$ for $0 \le t < BT_{\mathrm{bin}}$ and zero otherwise, with $T_{\mathrm{bin}} = 1/\kappa$. In bin $r$, a local passive modulator has amplitude transmission $q_r = (1+\epsilon s_r)/(1+\epsilon)$, with $s_r \in [-1,1]$ and $\epsilon = 0.5$. The unused output is discarded. The transmitted envelope $q_r f_0(t)$ is \emph{not} renormalized, and dumped photons still count towards the preparation budget. A source photon and a coherent input of mean one therefore have the same incident first-order signal profile for each sequence, without conditioning on successful encoding; this follows from the Fock-input formalism of Ref.~\cite{Baragiola2012}. The pair test uses two such preparations and a distinguishability label whose transfer is calibrated to be equal. Ordinary polarization-sensitive waveguides cannot simply be assumed to provide that label control.

For a prediction at bin $r$, the readout receives only counts from that bin, taken in four equal subintervals at the monitored drop port. With one input, the feature vector has five entries: an intercept and the mean count per trial in each subinterval. In the pair test it has ten: the intercept, the four subinterval means of each of the two monitored ports, and one joint feature, the mean product $\langle N_1 N_2\rangle$ of the two ports' counts over the whole bin. For identical cells and equal symbols the two ports have equal ideal means, so these ten entries are not ten independent directions. Same-port double counts need number resolution and are declared as extra features when used. Subintervals are timed from the source trigger with a fixed calibrated delay, and raw counts enter without accidental subtraction. Model probabilities refer to one photon, or a coherent pulse of mean one, at the encoder input, and to ideal detection at the monitored port. Measured preparation probability, efficiency, background and recovery enter the detector model of every arm. A detector that recovers more slowly than the window records at most one count per trial. This receiver memory acts differently on each input and feature. A single source photon gives at most one count, so its count probabilities do not change if the receiver starts each trial recovered and free of background. For a coherent input, the first recorded count falls in a subinterval with probability $e^{-\Lambda}(1-e^{-\mu})$, where $\mu$ is the ideal mean count in that subinterval and $\Lambda$ the mean count accumulated before it; for a pulse of mean one at the reference rates, a subinterval mean falls by up to 2.41\%. In the pair arm, two counts at one port lower a first-order mean by up to 1.52\% for indistinguishable and 0.95\% for distinguishable pairs, while a cross-port coincidence in one bin, with one count at each receiver, is unchanged. These maxima over all $2^{20}$ binary windows assume ideal efficiency. Background, afterpulsing, source impurity and incomplete recovery between trials change them and enter the calibrated detector model.

Targets are delayed reconstruction, $y_r = s_{r-d}$, and delayed parity, $y_r = s_{r-d}\,s_{r-d-1}$, for binary $s_r \in \{-1,+1\}$ and delays $d \ge 0$. A third target is the standard second-order NARMA (NARMA2) recurrence $y_{r+1} = 0.4\,y_r + 0.4\,y_r y_{r-1} + 0.6\,v_r^3 + 0.1$, with $v_r = (s_r+1)/4$, $s_r$ uniform in $[-1,1]$ and $y_0 = y_1 = 0$ in each window. Each trial replays one complete window and time-tags every count; the readout for bin $r$ is then restricted in software to that bin. Because the envelope is fixed, bin-$r$ counts do not depend on later symbols. The replay therefore equals a separate prefix experiment, and its trials are charged once per window. Neither later bins nor stored earlier counts enter this primary readout. A memoryless encoder-only receiver and a separately labelled buffered-history baseline identify what the source and preprocessing already supply. Finite-window reconstruction is not automatically a stationary memory-capacity measurement~\cite{Dambre2012}.

Retained, selectively reset and auxiliary-free arms remain distinct. The last matches the constant coherent response, not all pulse statistics. The proposed selective reset empties ring $b$ at every bin boundary and is instant in the model. Over the 128 binary windows it raises the mean count per trial about fourfold for one cell and threefold per port in the pair arm; the ratio is one in the first bin and exceeds ten in some later bins. A reset of finite duration changes these values and enters the model with its measured schedule. Every task control must first respond to its intended input. Exact few-photon simulation verifies the model; ideal feature-rank tests precede finite-count learning. Trial budgets follow each gate probability and its uncertainty. In the model, for the 128 binary windows of the configuration and ideal preparation and detection, single-count probabilities per bin are about $10^{-4}$ to $10^{-3}$ and the median cross-port coincidence probability per bin is near $10^{-7}$. The median per-bin suppression of these coincidences for indistinguishable pairs, relative to distinguishable pairs, is about 30\%. Millions of repetitions may be needed for sparse single-count features and hundreds of millions for coincidences, but no single budget guarantees a fixed relative precision for every feature. Symbol windows are drawn independently with recorded seeds and are the units of the data split: the ridge penalty is chosen by cross-validation over training windows, and test windows are used once. For example, 128 windows of $2 \times 10^8$ trials each, half for training and half for testing, need $2.56 \times 10^{10}$ trials for each pair condition and each arm. Such a window yields only tens of coincidences in a typical bin, even with ideal preparation and detection. A trial here is a source trigger that delivers the pair at the encoder inputs. At an assumed usable rate of 1\,MHz this takes about 7.1\,h per condition and arm; at 1\,kHz it would take about 296 days. Both pair conditions in all three arms need $1.5 \times 10^{11}$ trials, about 43\,h of serial acquisition at 1\,MHz, before further controls, repeated runs and overheads outside that rate. The source rate therefore decides whether the pair arm is feasible. The source package supplies a numerical reference, these checks and a schedule that lists source preparation, loading, selective reset, detector recovery, drift, calibration and duty factor as costs still to be measured; it claims no task advantage.

\subsection{Baselines and ablations}
\label{sec:baselines}

Two baselines match the mechanism directly. The closest is a software replica with the calibrated optical response, causal update, estimator and the independently specified statistics of its input and detector. An exact single-particle emulator can reproduce the corresponding photon experiment efficiently; this is different from declaring its light classical. A simpler bank of exponential moving averages followed by logistic regression or a small neural network tests whether filtered history suffices. It is not the exact nonlinear closed-loop device.

The domain baseline is the Canadian Fire Weather Index (FWI) system in its 1987 daily form~\cite{VanWagner1987}. Its moisture codes have weather-dependent drying and wetting; their nominal lags, defined for standard drying conditions, are reference scales, not constant linear filters. The configured comparator uses local-standard-time noon and the preceding noon-to-noon rainfall, assembled from the same ERA5-Land accumulations, with civil standard offsets fixed separately from daylight saving. The device and the index draw on the same available hourly weather history, although their summaries differ. Gradient-boosted trees~\cite{ChenGuestrin2016}, regional recent-event counts and training-region seasonal climatology provide practical references.

General comparisons include classical reservoirs~\cite{Jaeger2001,Appeltant2011}, spiking networks on neuromorphic processors~\cite{Maass2002,DaviesLoihi2018}, photonic quantum kernels~\cite{Yin2025} and a causal temporal convolutional network (TCN). The TCN is the primary sequence baseline: dilated causal convolutions in residual blocks, as described in Ref.~\cite{Bai2018}. Each forecast uses the same issue-time information and target. Unsupervised anomaly detection remains a different task. Results are reported both with matched feature/search budgets and with fully tuned classical baselines.

Ablations use the controls of Table~\ref{tab:controls}. Diagonal $K$ removes record sharing but retains local feedback; $J = 0$ removes coherent intercell mixing, not every memory. Pair conditions are compared at fixed incident preparations, with accepted-event matching reported separately at its extra cost. A saved actuator schedule tests features under that schedule, not a subtraction-based decomposition of the original closed loop. The retention-by-distinguishability interaction in Table~\ref{tab:comparisons} is an additional diagnostic, with changes to transfer, loss and noise reported. Training-only scaling, independent calibration, paired uncertainty units and multiplicity rules are fixed before confirmatory testing. A task tie limits the demonstrated benefit at that budget; it does not establish physical classicality or absence of memory.

\section{Expected results and impact}
\label{sec:impact}

Four outcomes would guide the next experiment.

\paragraph{Record memory matches but does not exceed a moving-average baseline.} This would show no demonstrated predictive gain beyond that baseline for the stated task and budget. Native optical inputs, latency or whole-system energy could still justify the hardware. It would not show that the device is classical or exhaust every possible quantum benefit.

\paragraph{A retained-mode gain is reproduced by the classical coupled-mode control.} The auxiliary dynamics would then help in a way explained by that control. The design target becomes a memory timescale matched to the task, useful also for classical neuromorphic photonics. The intermediate optimum found in a numerical qubit reservoir motivates testing, rather than maximizing, non-Markovianity~\cite{Sannia2026}.

\paragraph{Indistinguishable pairs outperform distinguishable pairs.} A four-mode feedback experiment already reports this kind of task benefit~\cite{DiBartolo2026}. The proposed retained-mode test asks a different question. Its joint features and finite-shot statistics must first offer information beyond the selected baseline. A positive interaction with retention motivates further investigation, but changes in survival, spectra and readout prevent automatic attribution to a uniquely memory-mediated pathway.

\paragraph{A retained-mode gain exceeds the stated classical physical controls.} This would support a specified quantum-resource contribution in the tested regime, not exclude every classical algorithm. The stronger claim that the memory itself is quantum requires the separate witness in Table~\ref{tab:comparisons}. Exact simulation of a small tile remains a verification tool.

The intended engineering outputs are calibrated photonic primitives, compact models fitted to measurements, small adaptive circuits, open simulation tools and reproducible benchmarks. These are planned outputs, not results already demonstrated by this roadmap.

\section{Risks and stage-gates}
\label{sec:risks}

\begin{table}[b]
\caption{Proposed stage-gates. Quantitative thresholds are design choices, not results, and apply to point estimates. Two-sided 95\% confidence intervals (CIs) use prespecified paired units: independent optical-history/device runs or environmental space--time blocks. A CI that excludes zero indicates a positive effect, not one that reaches the threshold. Search and multiplicity are handled before confirmatory testing.}
\label{tab:gates}
\tablesetup
\begin{tabularx}{\textwidth}{@{}L{1.95cm}L{2.2cm}Y@{}}
\toprule
\textbf{Gate} & \textbf{Object} & \textbf{Criterion (proposed)}\\
\midrule
G1 Simulation & Reference model & Verify analytical limits, port scaling, detector response, encoder causality and input sensitivity. Test feature rank and finite-shot performance independently. A null task effect is valid; it redirects the design rather than invalidating a verified model.\\
G2 Single cell & Route~A PQM & Squared fidelity $F = (\Tr\sqrt{\sqrt{\rho}\,\sigma\sqrt{\rho}})^2 \ge 0.95$ across the six inputs and transfer settings of Section~\ref{sec:primitive}, including vacuum. Also reach at least half of the ideal one-photon output probability $P_1$ and normalized coherence $\chi \ge 0.9$ at $R_k = 0.1$, 0.5 and 0.9. Held-out model NRMSE $\le 0.05$ (RMSE/target standard deviation); postselection is separate.\\
G3 Retained mode & Coupled-mode Route~B & Prespecified revival contrast $\ge 0.01$ of initial population with CI excluding zero under measured total loss. Compare retained and reset memory separately from stationary-matched removal. The model gives 1.39\% at the reference cell ($\gamma = 0.30\kappa$, $g = 0.5\kappa$) and 0.96\% at $x = 1$, so the margin is small. A $\gamma \simeq 0$ coupling illustration is not a universal visibility bound.\\
G4 Pair control & Pair-input tile & Visibility $V = (C_{\mathrm{dist}} - C_{\mathrm{ind}})/C_{\mathrm{dist}} \ge 0.9$ in a calibrated balanced Hong--Ou--Mandel test, not an arbitrary task output. Fix gates and report raw/background-treated counts. Any task benefit requires CI excluding zero at fixed incident budget; finite-shot precision is distinct from ideal expressivity. State the pair rate, windows and total time (Section~\ref{sec:validation}).\\
G5 Benchmark & Fire task & AP improvement $\ge 0.02$ absolute over multi-timescale filters, CI excluding zero, with recall no more than 0.02 below the baseline, each model at its frozen validation threshold. Report the realized test false-alert rates, regional persistence, training-region climatology, FWI and tuned baselines.\\
G6 System & Packaged tile & Report total energy per valid inference at the declared replay rate and equal predictive performance, including acquisition and cooling. This is a reporting requirement without a pass threshold; lower energy is a deployment objective, not a prerequisite for demonstrating a mechanism.\\
\bottomrule
\end{tabularx}
\end{table}

Three risks shape the proposed stage-gates in Table~\ref{tab:gates}.

\paragraph{The useful memory may be entirely classical.} The reference optical modes retain energy for nanoseconds, so they cannot bridge live daily arrivals. On the environmental benchmark, any multi-day history must sit in the controller record. Route~A is therefore tested first against the mechanism-matched baselines of Section~\ref{sec:baselines}; a task tie constrains the demonstrated benefit rather than proving physical classicality.

\paragraph{The selected features may hide quantum differences.} Single-photon and coherent inputs can share normalized first-order patterns under the restricted comparison of Section~\ref{sec:resources}, while their full counting statistics differ. Joint-count features can also be redundant. With exactly two photons in two lossless modes and ideal on/off detectors, at least one detector clicks, so $X_1 X_2 = X_1 + X_2 - 1$ and the joint feature is an affine function of the single-click features. This two-mode case is an analytical null, not the travelling-input protocol. Pair interference is the selected physical control, not a guarantee of extra useful feature directions. For independent transmission paths, pair acceptance scales quadratically with transmission; interfering paths require their actual joint probabilities.

\paragraph{Sampling can dominate throughput.} For a probability near one half, 2,500 independent trials give absolute standard error 0.01 and take 50\,\us{} at an assumed usable 50\,MHz. Sparse gates need more repetitions: relative precision $\epsilon_p$ requires approximately $(1-p)/(p\epsilon_p^2)$ trials. The full window, source/reset time, detector recovery and drift determine whether that trial rate is achievable. Acquisition can outweigh any fast optical evolution.

Table~\ref{tab:gates} turns these risks into proposed stage-gates. Numerical verification, evidence for a mechanism and deployment goals are distinct. Confidence intervals use independent device/history runs or paired environmental space--time blocks as appropriate. Training seeds and photon-shot uncertainty are reported separately. Endpoints and the treatment of multiple tasks or searched revival times are specified before confirmatory measurements.

\section{Conclusions}
\label{sec:conclusions}

Photonic quantum memristors can hold memory in a classical record, a retained optical mode, or both, on very different timescales. This roadmap sets out how to test whether that retention is useful, whether structured environmental dynamics changes its value, and whether a specified quantum resource contributes. These questions require different controls, inputs and measurements.

The first implementation is a calibrated record-feedback cell and a sparse tile. Its retrospective active-fire test compares engineered record memory with classical models of the same available history. Coupled-ring hardware follows a separate sequence of transfer, loss, loading and reset tests before fast time-bin tasks. In those tasks, coherent and quantum inputs share a causal encoding, while retained, reset and auxiliary-free controls have explicit preparation and measurement boundaries. Photon-pair interference is tested at a fixed incident budget, with success and any additional postselection cost reported.

The reference model supplies analytical limits; it is not evidence of a built device or of computational advantage. Negative results constrain the tested architecture, parameter regime and task. The stage-gates connect these tests to experimentally meaningful decisions without treating deployment efficiency as a prerequisite for demonstrating a physical mechanism.

\paragraph{Data and code availability.} No new experimental or environmental data were analysed. The environmental inputs are public: NASA FIRMS~\cite{FIRMS2026} and ERA5-Land~\cite{MunozSabater2021}.

\paragraph{Conflict of interest.} \textit{The authors declare no competing interests.}

\clearpage
\appendix

\section{Validation matrix}
\label{app:matrix}

Table~\ref{tab:matrix} summarizes the validation dimensions and the comparisons that support each claim. It separates mechanism tests from deployment objectives.

\begin{table}
\caption{Proposed validation matrix. Resource comparisons distinguish fixed incident preparations from optional accepted-event-matched diagnostics. The environmental rows score grid-cell days that are eligible in retrospect, count lead time to the first satellite detection and take false-alert rates at thresholds frozen on validation data; they are not a test of operational ignition warning.}
\label{tab:matrix}
\tablesetup
\begin{tabularx}{\textwidth}{@{}L{2.25cm}L{3.3cm}L{3.85cm}Y@{}}
\toprule
\textbf{Dimension} & \textbf{Metric} & \textbf{Baseline} & \textbf{Critical test}\\
\midrule
Temporal prediction & AP; sequence error & Exponential filters, FWI/trees, reservoirs, causal TCN & Improvement under equal available data and tuning budget.\\
Warning quality & False alerts per eligible grid-cell day; detection lead time & Domain thresholds; classical prediction & Lead time relative to first detection without inflated false alerts.\\
Cost & System energy; latency & CPU/GPU, neuromorphic and classical photonic implementations & Practical value after acquisition, preparation and idle power.\\
Memory & Retained, reset and removal differences & Clamped record, auxiliary-free, same-state classical dynamics & Benefit under the stated intervention, with input-sensitive controls and changes in gain/cost checked.\\
Quantum resource & Pair-condition task improvement & Distinguishable pairs, coherent inputs; exact quantum verification & Joint-observable effect at fixed incident resources and measured success.\\
Hardware & Reproducibility; drift; model error & Calibrated compact model & Stable packaged operation within the declared validity range.\\
Robustness & Performance under noise, drift and missing data & Classical robust models and quantum controls & Does the architecture remain stable under realistic perturbations?\\
\bottomrule
\end{tabularx}
\end{table}

\section{Hardware specification details}
\label{app:hardware}

This appendix collects the hardware specifications summarized in Section~\ref{sec:layer3}.

\subsection{Functions of the neuron primitive}
\label{app:functions}

Table~\ref{tab:functions} lists each computational function of the primitive in Section~\ref{sec:primitive}, its implementation, the model quantities and the test it requires. Functional analogies with ion channels are not literal equivalences, and a controller state, an optical state and a nonvolatile weight are validated differently.

\begin{table}
\caption{Functions of the neuron primitive, their implementation and required tests. Conductance analogies do not identify a biological circuit with the optical module.}
\label{tab:functions}
\tablesetup
\begin{tabularx}{\textwidth}{@{}L{2.25cm}L{4.1cm}L{4.1cm}Y@{}}
\toprule
\textbf{Function} & \textbf{Implementation} & \textbf{Model / measurement} & \textbf{Required test}\\
\midrule
Adaptive response & Tunable MZI with record feedback~\cite{Sanz2018,Spagnolo2022} & $R(\theta)$; phase and loss & Complex transfer and history dependence.\\
Fast / slow state & Two bounded filters; extension of measured feedback~\cite{Selimovic2026,Baldazzi2026} & $x_f, x_s, \lambda_j$ & Retention, stability and predictive value.\\
Retention / leak & Retained mode, delay or relaxing record~\cite{PichlerZoller2016} & $Q_L, g, \kappa, \tau_j$ & Survival and stated memory diagnostic.\\
Persistent weight & Register or qualified phase trim~\cite{Delaney2021} & Programmed bias and write/read response & Retention, endurance, read disturbance and total energy.\\
Spike-like output & Threshold plus reset or refractory control~\cite{HodgkinHuxley1952,Brand2026} & Event, recovery and adaptation variables & Excitability/recovery, not threshold crossings alone.\\
Measurement / links & Photon detector or separate CV receiver; optical and record graphs & Outcome distribution, gate, timing and links & Efficiency, noise, recovery and acquisition cost~\cite{Paparelle2026,Pernice2012}.\\
\bottomrule
\end{tabularx}
\end{table}

\subsection{Interferometer scaling and multiplexing}
\label{app:scaling}

A universal $M$-mode interferometer uses $M(M-1)/2$ tunable two-mode mixers, phase controls and optical depth of order $M$~\cite{Clements2016}. Passive embedding in a larger unitary, or attenuation between meshes, implements a contraction $T^\dagger T \le I$~\cite{Tischler2018}. A general target $W$ can be rescaled to $T = W/s$ with $s \ge \|W\|_2$; the resulting signal reduction remains in the success and noise budgets. Singular values above one require active gain and its additional quantum-noise channels~\cite{Tischler2018}. A 20-mode SiN processor achieved 97.4\% amplitude fidelity for Haar-random transformations at mean optical loss 2.9\,dB; these describe its linear fabric, not a feedback cell~\cite{Taballione2023}.

Multiplexing exchanges resources (Table~\ref{tab:architectures}). Time slots reuse cells at the cost of acquisition and, for optical recurrence, delay. Frequency channels supply parallel modes, but static couplers do not mix distinct frequencies; cross-frequency processing needs modulation or conversion. A shared actuator need not provide independent channel settings. Multiplexed CV/GBS modes are not automatically independent neurons~\cite{GarciaBeni2023,Paparelle2026,Cimini2026}. Beam splitters distribute amplitudes; they do not copy unknown states. Records can be copied, but measure-and-reprepare links are classical interfaces.

\begin{table}
\caption{Architecture trade-offs. Optical depth and electronic feedback degree are separate resources. Passive non-unitary transformations are contractions; rescaling and gain have explicit costs.}
\label{tab:architectures}
\tablesetup
\begin{tabularx}{\textwidth}{@{}L{2.25cm}L{3.3cm}L{4.0cm}Y@{}}
\toprule
\textbf{Architecture} & \textbf{Connection} & \textbf{Scaling resource} & \textbf{Constraint}\\
\midrule
Feed-forward mesh & Tunable passive mixing & $M(M-1)/2$ mixers for an $M$-mode unitary~\cite{Clements2016} & Loss and phase error; $T^\dagger T \le I$. General $W$ needs rescaling or noisy active gain~\cite{Tischler2018}.\\
Sparse PQM tile & Shallow optics; sparse records & $O(dN)$ directed record links & Acquisition, delay and stability; count optical paths separately.\\
Coherent recurrence & Field returns before discard & Retained modes, delay and repeated loss~\cite{PichlerZoller2016} & Survival and phase stability through the complete sequence.\\
Time / frequency & Reuse cells or spectral modes & Slots, bandwidth and measured features~\cite{GarciaBeni2023,Paparelle2026} & No automatic independent weights; frequency mixing needs conversion.\\
Multiple tiles & Optical or declared classical links & Transmission and control interfaces & Packaging, required coherence and cross-tile calibration.\\
\bottomrule
\end{tabularx}
\end{table}

\subsection{Timing, memory depth and photon budget}
\label{app:timing}

\paragraph{Timing boundaries.} The optical repetition period $T_{\mathrm{rep}}$, electronics command tick $T_{\mathrm{cmd}}$, model state-update interval $T_{\mathrm{update}}$ and represented data interval $\Delta t_{\mathrm{data}}$ are specified separately. Filtering also has an acquisition or correlation time, and actuators have a settling response. Continuous-wave input uses flux and acquisition windows instead of a pulse period. With $q$ model updates per sample, $T_{\mathrm{embed}} = qT_{\mathrm{update}}$ for the serial reference schedule; it need not equal $\Delta t_{\mathrm{data}}$.

For the non-pipelined, acquire-then-update protocol considered here, with non-overlapping timing terms, the update interval is bounded by
\begin{equation}
\begin{aligned}
T_{\mathrm{update}} &\ge T_{\mathrm{acq}} + \tau_{\mathrm{loop}},\\
\tau_{\mathrm{loop}} &= \tau_{\mathrm{det}} + \tau_{\mathrm{logic}} + \tau_{\mathrm{drive}} + \tau_{\mathrm{settle}} + \tau_{\mathrm{link}}.
\end{aligned}
\label{eq:updatebound}
\end{equation}
Here $T_{\mathrm{acq}}$ ends with the last optical trial in the estimator, and $\tau_{\mathrm{loop}}$ contains only remaining detection, logic, drive, settling and link delays. Terms already included in an end-to-end measurement are not counted again. This inequality describes a non-overlapping, held-setting protocol, not every implementation. Pipelined or continuously filtered feedback uses its actual causal delays and does not require each command to await an independent new batch.

In Spagnolo's apparatus, the 20-kSa/s command loop was faster than the 100-ms estimator and roughly 34-ms actuator response~\cite{Spagnolo2022}. Those latter quantities limit independently resolved optical features, not the 50-\us{} command tick. Bulk exposures and coupled-device bins have their own acquisition and communication costs~\cite{Baldazzi2026,DiMicco2025}. The $(23 \pm 3)$-ns cryogenic feed-forward latency~\cite{Thiele2025} concerns one detector--logic--modulator chain; it adds estimated cable delay and modulator rise time, about 1.5\,ns each, to a measured logic delay of $(20 \pm 2)$\,ns. System timing jitter, such as $4.3 \pm 0.2$\,ps at 1550\,nm~\cite{Korzh2020}, is timestamp uncertainty rather than recovery time, throughput or loop latency.

A first-order cutoff $f_c$ gives a time constant $\tau = 1/(2\pi f_c)$, not a settled step. Settling to a fractional residual $\delta$ takes $-\tau\ln\delta$. At 4.62\,Hz these are 34.45\,ms for one time constant and 158.64\,ms for 1\% residual. The latter, not 34\,ms, enters a 1\%-settled serial budget. Electro-optic bandwidth also does not remove driver, source, counter or host delays.

For a fixed-coupling cavity with only loss during storage, and a waveguide delay,
\begin{equation}
\tau_E = \frac{Q_L}{\omega_0}, \qquad \tau_d = \frac{n_g L}{c}, \qquad P_{\mathrm{surv}}(T_{\mathrm{use}}) = e^{-T_{\mathrm{use}}/\tau_E}.
\label{eq:storage}
\end{equation}
$Q_L$ is loaded quality factor, $\tau_E$ the energy lifetime and $T_{\mathrm{use}}$ the storage duration; the field-amplitude lifetime is $2\tau_E$. The requirement $P_{\mathrm{surv}} \ge P_{\min}$ gives $\tau_E \ge T_{\mathrm{use}}/[-\ln P_{\min}]$. At 1550\,nm and $Q_L = 10^6$, $\tau_E = 0.823$\,ns and survival for 1\,ns is about 0.297. A 90\% survival target needs $Q_L \simeq 1.15\times10^7$, corresponding to an isolated fixed-coupling linewidth of about 17\,MHz. Lifetime alone does not establish efficient loading of nanosecond pulses. Coupled-ring transfer, pulse matching and any switched loading determine preparation/retrieval efficiencies~\cite{GardinerCollett1985}. A 1\,\us{} delay at $n_g = 2$ requires 150\,m. These calculated examples exclude phase noise and write/read loss.

Replay speed also depends on how the filter is implemented. If a digital controller keeps $\lambda_j$ fixed, its memory in update steps is unchanged when the clock changes; its effective physical time constant changes. For a fixed analogue $\tau_j$, or a digital filter programmed to preserve that physical $\tau_j$, changing $T_{\mathrm{update}}$ changes retention in data-sample units. The encoding and update schedule must specify which quantity is held fixed.

\paragraph{Acquisition and loss.} For $S$ independent Bernoulli trials with success probability $p$, the standard error is $\sqrt{p(1-p)/S}$. At $p = 1/2$, absolute standard error 0.01 requires 2,500 trials; it is neither 1\% relative error nor a 95\% interval half-width of 0.01. Rare joint events, background, recovery and correlations need a calibrated uncertainty model. Inferring incident flux from a small monitor tap can be ill-conditioned. Preparation, herald information and the detector response determine which statistic is estimated; on/off clicks are not presumed to be linear photon counts~\cite{Sperling2012}.

For a specified serial signal path,
\begin{equation}
\eta_{\mathrm{opt}} = \eta_{\mathrm{I/O}} \prod_i t_i(1-r_i), \qquad P_{\mathrm{valid}} \simeq p_{\mathrm{src}}\,\eta_{\mathrm{opt}}\,\eta_{\mathrm{det}}.
\label{eq:budget}
\end{equation}
Here $\eta_{\mathrm{I/O}}$ is the stated input/output coupling transmission, $t_i$ is excess signal-path transmission, $r_i$ a separately counted monitor fraction, and $p_{\mathrm{src}}$ the required-state preparation probability. The reference rail avoids the signal rail's tap. Monitoring already included in measured transmission is not multiplied again. Eight stages with $t = 0.9$ and $r = 0.1$ retain $0.81^8 \simeq 18.5\%$ before other losses. Interfering paths and multiphoton acceptance require their joint scattering and detector model.

Loss can alter the computed features as well as reduce count rates. In a two-PQM numerical study, increasing the integration time did not recover performance at high modelled photon loss~\cite{WangEntropy2026}. This is a model-specific simulation, and its error normalization differs from that used in the coupled-device experiment, so the normalized errors are not directly comparable. Total success probability is reported alongside any postselected state quality.

\subsection{Photonic platforms and functional materials}
\label{app:platforms}

Platform selection follows wavelength, encoding, loss and readout. The reference design combines SiN routing with selected actuators and external or co-packaged detection. Silicon provides another route to dense routing and industrial integration. Visible colour-centre experiments and telecom experiments require different material and detector choices; their performance figures cannot be combined into one assumed device specification.

Bose et al.\ reported TM-mode losses down to 1.77\,dB/m at 1550\,nm, with a median of 3.26\,dB/m over 1520--1630\,nm, for 80-nm-thick cores in an anneal-free SiN process with deposition at no more than 250\,$^\circ$C on a wafer with pre-existing thermal oxide. The result is specific to that geometry~\cite{Bose2024}. Lithium-niobate (LN) modulators have demonstrated less than 0.5\,dB on-chip loss~\cite{WangLN2018}, and barium-titanate (BTO) devices on one platform reached an effective Pockels coefficient near 200\,pm/V at 4\,K; their electro-optic response stayed flat up to 30\,GHz, the highest frequency the cryogenic setup could measure~\cite{Eltes2020}. These are component measurements. Table~\ref{tab:platforms} identifies the qualification measurements that remain necessary.

Nonvolatile memory is useful where it replaces a measured cost, such as a continuously powered phase bias. Sb$_2$Se$_3$ provides a low-loss phase-programming example~\cite{Delaney2021}. The material-memory examples in Section~\ref{sec:landscape} sharpen the trade-off. Program-and-hold trimming differs from event-by-event adaptation. Write energy, endurance and phase variation remain open~\cite{Youngblood2023}, and read disturbance is a device-level qualification item. An absorbing or strongly heated element is initially placed on an auxiliary or control path; placement on a quantum path requires a quantified loss--benefit comparison.

Sources and receivers are separate modules in the first implementation. Telecom superconducting nanowire single-photon detectors (SNSPDs) require cooling, whereas visible silicon single-photon avalanche diodes (SPADs) are not direct 1550-nm substitutes. Homodyne receivers measure quadratures with a local oscillator and are not interchangeable photon counters~\cite{Paparelle2026,Pernice2012,Govdeli2024}.

Diamond microchiplets offer a later source or spin--photon interface. Wan et al.\ integrated 128 channels with aluminium-nitride photonics~\cite{Wan2020}. This is a packaging precedent, not a demonstrated synaptic weight or an optical storage lifetime. External sources and receivers keep the first PQM experiment separate from that integration challenge.

\begin{table}
\caption{Platform selection and qualification. Cited results concern individual components, not simultaneous specifications of a complete PQM tile.}
\label{tab:platforms}
\tablesetup
\begin{tabularx}{\textwidth}{@{}L{2.0cm}L{4.4cm}L{4.1cm}Y@{}}
\toprule
\textbf{Module} & \textbf{Candidate / evidence} & \textbf{Integration concern} & \textbf{Acceptance measurement}\\
\midrule
Passive fabric & SiN or silicon; thin-core SiN down to 1.77\,dB/m at deposition $\le 250\,^\circ$C~\cite{Bose2024} & Cross-section, oxide, bends, thermal budget & Packaged path loss, coupling, linewidth and wafer spread.\\
Actuation & Selected LN or BTO modules~\cite{WangLN2018,Eltes2020} & Bonding, electrodes, load and heat & Complex phase, settling, excess loss and update energy.\\
Nonvolatile trim & Sb$_2$Se$_3$ or electronic storage~\cite{Dutta2026,Delaney2021} & Encapsulation, heating, contamination, read disturbance & Retention, cycling, phase error and net holding-power reduction.\\
Source / emitter & External source first; qualified integrated module later~\cite{Wan2020} & Spectral match, coupling, indistinguishability & Preparation probability, statistics and packaged efficiency.\\
Detection & Telecom SNSPD, visible Si SPAD or CV receiver~\cite{Pernice2012,Govdeli2024} & Cooling, isolation, filtering and receiver bandwidth & Calibrated response, noise, recovery, jitter and acquisition.\\
Package / control & Fibre/bonded links; field-programmable gate array or dedicated control & Alignment, wiring, thermal coupling, access & Complete timing schedule, link drift, yield and recovery.\\
\bottomrule
\end{tabularx}
\end{table}

\subsection{Manufacturing and heterogeneous integration}
\label{app:manufacturing}

\begin{figure}
\centering
\includegraphics[width=\textwidth]{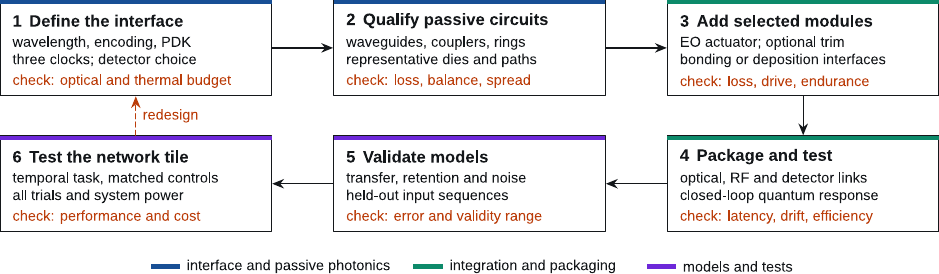}
\caption{Proposed fabrication and qualification loop. Optical interfaces, materials, packaging and compact models are validated before benchmarking a tile. The process order depends on thermal budgets and heterogeneous integration~\cite{Youngblood2023,Elshaari2020}. The diagram specifies qualification tasks, not achieved yield or complete foundry compatibility.}
\label{fig:fab}
\end{figure}

Figure~\ref{fig:fab} organizes fabrication as a development loop. First, interfaces are fixed: wavelength, encoding, optical ports, detector type, the three-clock mapping and the loss budget. The process design kit (PDK), test structures and acceptable device variation are specified before tile layout. Packaging constraints enter at this stage.

Second, passive photonics is qualified. Measurements cover waveguides, bends, crossings, couplers, MZIs and any retained-mode structures. Propagation loss, coupling, splitting balance, complex transfer response, resonance linewidth and die-to-die spread are measured on representative layouts.

Third, selected active modules are added. High-temperature steps precede thermally sensitive films, detectors and memory layers where the chosen process permits that sequence. Bonding and chiplet placement are alternatives to monolithic growth, with transition-loss and alignment requirements~\cite{Elshaari2020}. Phase-change-material integration adds deposition, patterning, encapsulation, contamination control and write-heating constraints; electro-optic sections need RF-electrode, impedance and optical-transition design~\cite{Youngblood2023,WangLN2018,Eltes2020}.

Fourth, the packaged loop is tested. Fibre attachment, RF links, shielding, temperature control and detector protection are included in the design. Filtering, switching or separate calibration intervals isolate bright test light from quantum measurements. External detectors and a field-programmable gate array (FPGA) allow the update law to be changed before committing to tighter integration. Co-packaging follows when measured power, latency or interconnect costs justify it.

Fifth, reusable models are extracted. Each cell records transfer functions, parameter distributions, update laws, acquisition boundaries and validity ranges. Models are tested on held-out sequences and after packaging and thermal cycling. Finally, the tile is benchmarked. Disagreements between model and measurement feed back into topology, material placement and test coverage before another fabrication run.

The 300-mm platform of the PsiQuantum team provides an industrial precedent; the team previews low-loss SiN waveguides and BTO phase shifters as next-generation technologies~\cite{PsiQuantum2025}. A reusable PQM PDK cell needs statistical optical, electrical and timing models alongside layout and design rules.

\subsection{Control, calibration and reproducibility}
\label{app:control}

Control separates local updates, slower operating-point correction and task-level training. Reference paths, reproducible inputs and an automated recovery routine are included in the circuit. Self-calibrating photonic-integrated-circuit experiments show how measurements can restore the mapping between electrical commands and optical response; the method and overhead depend on the architecture~\cite{XuSelfcal2022}. Cryogenic control electronics can shorten connections but add heat and power that belong in the system budget; the cited feed-forward apparatus is one specific example~\cite{Thiele2025}.

Near a calibrated operating point, thermal coupling is represented by
\begin{equation}
\delta\phi_i = \sum_j C_{ij}\,\delta P_j.
\label{eq:thermal}
\end{equation}
The response matrix $C_{ij}$ has units of radians per watt. It, or a suitable dynamic model, is measured. Repeated tiles support reusable routines, although interactions across tiles can make calibration cost grow faster than linearly.

Reported quantities include usable yield, drift, update reproducibility, controller saturation, detector recovery and recalibration time. Uncertainty in model parameters is propagated into network predictions whenever it materially changes task performance.

\section{Derivations for the reference neuron model}
\label{app:derivations}

\subsection{Static response and adiabatic elimination}
\label{app:static}

At fixed $x$, the quadratic Hamiltonian and linear loss operators in Eq.~\eqref{eq:model} give closed linear equations for the mean amplitudes $\alpha = \langle a\rangle$ and $\beta = \langle b\rangle$:
\begin{equation}
\begin{aligned}
\dot{\alpha} &= -(i\Delta + \gamma/2)\alpha - iu - ig\beta,\\
\dot{\beta} &= -(i\Delta_b + \kappa/2)\beta - ig\alpha.
\end{aligned}
\label{eq:mean}
\end{equation}
For constant $u$, $\Delta_b = 0$ and $\kappa > 0$, the stationary second equation gives $\beta = -2ig\alpha/\kappa$. Substitution yields $\alpha = -iu/[(\gamma + \Gamma_{\mathrm{eff}})/2 + i\Delta]$ with $\Gamma_{\mathrm{eff}} = 4g^2/\kappa$, for any ratio $g/\kappa$ with a stable stationary state. The auxiliary-free control $\dot{\alpha} = -[i\Delta + (\gamma + \Gamma_{\mathrm{eff}})/2]\alpha - iu$ matches this coherent amplitude and the mean emitted flux at the unchanged monitored port. Dynamical elimination additionally requires $\kappa/2$ to exceed coupling and relevant system/modulation rates so that $\beta$ follows $\alpha$. Static matching alone imposes no such transient equivalence.

\subsection{Backflow condition}
\label{app:backflow}

Set $u = 0$, $\Delta = \Delta_b = 0$ and hold $x$ fixed. The auxiliary starts in vacuum and both loss reservoirs are vacuum. In the one-excitation sector, no-jump amplitudes $c$ for $a$ and $d$ for $b$ obey
\begin{equation}
\dot{c} = -\frac{\gamma}{2}c - igd, \qquad \dot{d} = -\frac{\kappa}{2}d - igc, \qquad c(0) = 1,\quad d(0) = 0,
\label{eq:amps}
\end{equation}
and the reduced dynamics of the neuron mode is an amplitude-damping channel,
\begin{equation}
\ket{1}\bra{1} \longmapsto |c(t)|^2\ket{1}\bra{1} + \bigl(1 - |c(t)|^2\bigr)\ket{0}\bra{0}.
\label{eq:adc}
\end{equation}
For this amplitude-damping channel, trace distance increases for suitable pairs of initial states exactly when $|c(t)|$ increases~\cite{BLP2009}; equatorial orthogonal qubit states give trace distance $|c(t)|$. The same transfer-amplitude equations describe classical lossy coupled resonators. Their eigenvalues are $\lambda_\pm = -(\gamma+\kappa)/4 \pm s$, where $s = \sqrt{(\kappa-\gamma)^2/16 - g^2}$.

If $4g > |\kappa - \gamma|$, define $\Omega = \sqrt{g^2 - (\kappa-\gamma)^2/16}$. Then
\begin{equation}
c(t) = e^{-(\gamma+\kappa)t/4}\left[\cos(\Omega t) + \frac{\kappa-\gamma}{4\Omega}\sin(\Omega t)\right].
\label{eq:revival}
\end{equation}
This solution crosses zero and revives in modulus. For $4g < |\kappa - \gamma|$, $s > 0$ and $c(t) = Ae^{\lambda_+ t} + (1-A)e^{\lambda_- t}$, where $A = [(\kappa-\gamma)/4 + s]/(2s)$. If $\gamma > \kappa$ and $g > 0$, then $A < 0$ and the amplitude crosses zero before tending to zero from below. If $\kappa > \gamma$, $A \ge 1$ and $c'(t)e^{-\lambda_- t} = A\lambda_+ e^{2st} + (1-A)\lambda_-$ starts at $-\gamma/2 \le 0$ and decreases, so the amplitude decreases monotonically. At $s = 0$, $c(t) = [1 + (\kappa-\gamma)t/4]e^{-(\gamma+\kappa)t/4}$: it is monotone for $\kappa > \gamma$ and crosses zero for $\gamma > \kappa$. At $g = 0$, $c(t) = e^{-\gamma t/2}$ for every $\kappa$. Combining the cases gives backflow if and only if $g > 0$ and $\kappa < \gamma + 4g$.

Mathematical existence and experimental visibility differ. At $\gamma = 0$, Eq.~\eqref{eq:revival} gives first revived populations of about 0.164\%, 1\%, 2.66\% and 10.8\% at $g/\kappa = 0.35, 0.423, 0.5, 0.75$. For $\gamma = \kappa$ and $g/\kappa = 0.5$, the first maximum after the zero is $\frac{1}{2}e^{-3\pi/2} \simeq 0.449\%$. These examples do not set a universal visibility threshold; measured total damping, preparation, detector response and trial budget enter a prespecified contrast test. For small nonzero $g$ with $\gamma > \kappa$, a very late revival can be negligible. The criterion concerns undriven fixed-setting dynamics, not a driven feedback device.

For a calibrated one-shot population measurement, a small revived population $p$ detected with efficiency $\eta$ has estimator standard error approximately $\sqrt{p/(\eta S)}$. A 1\% revival at $\eta = 0.5$ thus needs about 5,000 independent trials for a nominal five-standard-error separation, before background and uncertainty in the preceding minimum. Fixed-coupler leakage is different: a short gate has probability approximately $\eta\gamma_m\delta t\,p$, so the cost rises by roughly $1/(\gamma_m\delta t)$. Bright pulses can first verify the same classical transfer dynamics; a quantum-memory claim still requires its own test.

\bibliographystyle{unsrtnat}
\bibliography{references}

@article{Markovic2020,
  author  = {Markovi{\'c}, Danijela and Grollier, Julie},
  title   = {{Quantum neuromorphic computing}},
  journal = {Applied Physics Letters},
  volume  = {117},
  pages   = {150501},
  year    = {2020},
  doi     = {10.1063/5.0020014}
}

@article{Shastri2021,
  author  = {Shastri, Bhavin J. and Tait, Alexander N. and Thomas Ferreira de Lima and Pernice, Wolfram H. P. and Bhaskaran, Harish and Wright, C. David and Prucnal, Paul R.},
  title   = {{Photonics for artificial intelligence and neuromorphic computing}},
  journal = {Nature Photonics},
  volume  = {15},
  pages   = {102--114},
  year    = {2021},
  doi     = {10.1038/s41566-020-00754-y}
}

@article{HodgkinHuxley1952,
  author  = {Hodgkin, Alan L. and Huxley, Andrew F.},
  title   = {{A quantitative description of membrane current and its application to conduction and excitation in nerve}},
  journal = {The Journal of Physiology},
  volume  = {117},
  pages   = {500--544},
  year    = {1952},
  doi     = {10.1113/jphysiol.1952.sp004764}
}

@article{Breuer2016,
  author  = {Breuer, Heinz-Peter and Laine, Elsi-Mari and Piilo, Jyrki and Vacchini, Bassano},
  title   = {{Colloquium: Non-Markovian dynamics in open quantum systems}},
  journal = {Reviews of Modern Physics},
  volume  = {88},
  pages   = {021002},
  year    = {2016},
  doi     = {10.1103/RevModPhys.88.021002}
}

@book{BreuerPetruccione2007,
  author    = {Breuer, Heinz-Peter and Petruccione, Francesco},
  title     = {{The Theory of Open Quantum Systems}},
  publisher = {Oxford University Press},
  address   = {Oxford},
  year      = {2007},
  doi       = {10.1093/acprof:oso/9780199213900.001.0001},
  note      = {Paperback edition; first published 2002}
}

@article{Pfeiffer2016,
  author  = {Pfeiffer, Paul and Egusquiza, {\'I}{\~n}igo L. and Massimiliano Di Ventra and Sanz, Mikel and Solano, Enrique},
  title   = {{Quantum memristors}},
  journal = {Scientific Reports},
  volume  = {6},
  pages   = {29507},
  year    = {2016},
  doi     = {10.1038/srep29507}
}

@article{Sanz2018,
  author  = {Sanz, Mikel and Lamata, Lucas and Solano, Enrique},
  title   = {{Invited article: Quantum memristors in quantum photonics}},
  journal = {APL Photonics},
  volume  = {3},
  pages   = {080801},
  year    = {2018},
  doi     = {10.1063/1.5036596}
}

@article{Spagnolo2022,
  author  = {Spagnolo, Michele and Morris, Joshua and Piacentini, Simone and Antesberger, Michael and Massa, Francesco and Crespi, Andrea and Ceccarelli, Francesco and Osellame, Roberto and Walther, Philip},
  title   = {{Experimental photonic quantum memristor}},
  journal = {Nature Photonics},
  volume  = {16},
  pages   = {318--323},
  year    = {2022},
  doi     = {10.1038/s41566-022-00973-5}
}

@article{Selimovic2026,
  author  = {Selimovi{\'c}, Mirela and others},
  title   = {{Experimental neuromorphic computing based on quantum memristor}},
  journal = {PRX Quantum},
  volume  = {7},
  pages   = {033067},
  year    = {2026},
  doi     = {10.1103/jknv-3tx7}
}

@article{Sannia2026,
  author  = {Sannia, Antonio and Ricard Ravell Rodr{\'\i}guez and Giorgi, Gian Luca and Zambrini, Roberta},
  title   = {{Non-Markovianity and memory enhancement in quantum reservoir computing}},
  journal = {npj Quantum Information},
  volume  = {12},
  pages   = {111},
  year    = {2026},
  doi     = {10.1038/s41534-026-01257-4}
}

@article{Baldazzi2026,
  author  = {Baldazzi, Alessio and Roy Philip George Konnoth Ancel and Guaraldo, Sebastiano and Fattori, Ivan and Chen, Xuan and Ziad Abi Akar and Deturche, Regis and Azzini, Stefano and Couteau, Christophe and Pavesi, Lorenzo},
  title   = {{Coupled integrated photonic quantum memristors using a single photon source made of a colour center}},
  journal = {Opto-Electronic Advances},
  volume  = {9},
  pages   = {260048},
  year    = {2026},
  doi     = {10.29026/oea.2026.260048}
}

@article{Burkitt2006,
  author  = {Burkitt, Anthony N.},
  title   = {{A review of the integrate-and-fire neuron model: I. Homogeneous synaptic input}},
  journal = {Biological Cybernetics},
  volume  = {95},
  pages   = {1--19},
  year    = {2006},
  doi     = {10.1007/s00422-006-0068-6}
}

@article{FitzHugh1961,
  author  = {FitzHugh, Richard},
  title   = {{Impulses and physiological states in theoretical models of nerve membrane}},
  journal = {Biophysical Journal},
  volume  = {1},
  pages   = {445--466},
  year    = {1961},
  doi     = {10.1016/S0006-3495(61)86902-6}
}

@article{MorrisLecar1981,
  author  = {Morris, Catherine and Lecar, Harold},
  title   = {{Voltage oscillations in the barnacle giant muscle fiber}},
  journal = {Biophysical Journal},
  volume  = {35},
  pages   = {193--213},
  year    = {1981},
  doi     = {10.1016/S0006-3495(81)84782-0}
}

@article{Izhikevich2003,
  author  = {Izhikevich, Eugene M.},
  title   = {{Simple model of spiking neurons}},
  journal = {IEEE Transactions on Neural Networks},
  volume  = {14},
  pages   = {1569--1572},
  year    = {2003},
  doi     = {10.1109/TNN.2003.820440}
}

@article{Chua1971,
  author  = {Chua, Leon O.},
  title   = {{Memristor---the missing circuit element}},
  journal = {IEEE Transactions on Circuit Theory},
  volume  = {18},
  pages   = {507--519},
  year    = {1971},
  doi     = {10.1109/TCT.1971.1083337}
}

@article{Brand2026,
  author  = {Brand, Dean and Dibenedetto, Domenica and Petruccione, Francesco},
  title   = {{Canonical quantization of a memristive leaky integrate-and-fire neuron circuit}},
  journal = {Physical Review Research},
  volume  = {8},
  pages   = {013131},
  year    = {2026},
  doi     = {10.1103/y61v-2bxf}
}

@techreport{Jaeger2001,
  author      = {Jaeger, Herbert},
  title       = {{The ``echo state'' approach to analysing and training recurrent neural networks}},
  type        = {GMD Report},
  number      = {148},
  institution = {German National Research Center for Information Technology (GMD)},
  address     = {Sankt Augustin},
  year        = {2001},
  url         = {https://www.ai.rug.nl/minds/uploads/EchoStatesTechRep.pdf},
  note        = {Linked author version includes the erratum dated 26 January 2010}
}

@article{Maass2002,
  author  = {Maass, Wolfgang and Natschl{\"a}ger, Thomas and Markram, Henry},
  title   = {{Real-time computing without stable states: A new framework for neural computation based on perturbations}},
  journal = {Neural Computation},
  volume  = {14},
  pages   = {2531--2560},
  year    = {2002},
  doi     = {10.1162/089976602760407955}
}

@article{VanderSande2017,
  author  = {{Van der Sande}, Guy and Brunner, Daniel and Soriano, Miguel C.},
  title   = {{Advances in photonic reservoir computing}},
  journal = {Nanophotonics},
  volume  = {6},
  pages   = {561--576},
  year    = {2017},
  doi     = {10.1515/nanoph-2016-0132}
}

@article{Markram1998,
  author  = {Markram, Henry and Wang, Yun and Tsodyks, Misha},
  title   = {{Differential signaling via the same axon of neocortical pyramidal neurons}},
  journal = {Proceedings of the National Academy of Sciences},
  volume  = {95},
  pages   = {5323--5328},
  year    = {1998},
  doi     = {10.1073/pnas.95.9.5323}
}

@article{Gorini1976,
  author  = {Gorini, Vittorio and Kossakowski, Andrzej and Sudarshan, E. C. G.},
  title   = {{Completely positive dynamical semigroups of $N$-level systems}},
  journal = {Journal of Mathematical Physics},
  volume  = {17},
  pages   = {821--825},
  year    = {1976},
  doi     = {10.1063/1.522979}
}

@article{Lindblad1976,
  author  = {Lindblad, G{\"o}ran},
  title   = {{On the generators of quantum dynamical semigroups}},
  journal = {Communications in Mathematical Physics},
  volume  = {48},
  pages   = {119--130},
  year    = {1976},
  doi     = {10.1007/BF01608499}
}

@article{Nakajima1958,
  author  = {Nakajima, Sadao},
  title   = {{On quantum theory of transport phenomena: Steady diffusion}},
  journal = {Progress of Theoretical Physics},
  volume  = {20},
  pages   = {948--959},
  year    = {1958},
  doi     = {10.1143/PTP.20.948}
}

@article{Zwanzig1960,
  author  = {Zwanzig, Robert},
  title   = {{Ensemble method in the theory of irreversibility}},
  journal = {The Journal of Chemical Physics},
  volume  = {33},
  pages   = {1338--1341},
  year    = {1960},
  doi     = {10.1063/1.1731409}
}

@article{Garraway1997,
  author  = {Garraway, Barry M.},
  title   = {{Nonperturbative decay of an atomic system in a cavity}},
  journal = {Physical Review A},
  volume  = {55},
  pages   = {2290--2303},
  year    = {1997},
  doi     = {10.1103/PhysRevA.55.2290}
}

@article{Tamascelli2018,
  author  = {Tamascelli, Dario and Smirne, Andrea and Huelga, Susana F. and Plenio, Martin B.},
  title   = {{Nonperturbative treatment of non-Markovian dynamics of open quantum systems}},
  journal = {Physical Review Letters},
  volume  = {120},
  pages   = {030402},
  year    = {2018},
  doi     = {10.1103/PhysRevLett.120.030402}
}

@article{TanimuraKubo1989,
  author  = {Tanimura, Yoshitaka and Kubo, Ryogo},
  title   = {{Time evolution of a quantum system in contact with a nearly Gaussian--Markoffian noise bath}},
  journal = {Journal of the Physical Society of Japan},
  volume  = {58},
  pages   = {101--114},
  year    = {1989},
  doi     = {10.1143/JPSJ.58.101}
}

@article{PichlerZoller2016,
  author  = {Pichler, Hannes and Zoller, Peter},
  title   = {{Photonic circuits with time delays and quantum feedback}},
  journal = {Physical Review Letters},
  volume  = {116},
  pages   = {093601},
  year    = {2016},
  doi     = {10.1103/PhysRevLett.116.093601}
}

@article{BLP2009,
  author  = {Breuer, Heinz-Peter and Laine, Elsi-Mari and Piilo, Jyrki},
  title   = {{Measure for the degree of non-Markovian behavior of quantum processes in open systems}},
  journal = {Physical Review Letters},
  volume  = {103},
  pages   = {210401},
  year    = {2009},
  doi     = {10.1103/PhysRevLett.103.210401}
}

@article{Rivas2010,
  author  = {Rivas, {\'A}ngel and Huelga, Susana F. and Plenio, Martin B.},
  title   = {{Entanglement and non-Markovianity of quantum evolutions}},
  journal = {Physical Review Letters},
  volume  = {105},
  pages   = {050403},
  year    = {2010},
  doi     = {10.1103/PhysRevLett.105.050403}
}

@article{Pollock2018,
  author  = {Pollock, Felix A. and Rodr{\'\i}guez-Rosario, C{\'e}sar and Frauenheim, Thomas and Paternostro, Mauro and Modi, Kavan},
  title   = {{Operational Markov condition for quantum processes}},
  journal = {Physical Review Letters},
  volume  = {120},
  pages   = {040405},
  year    = {2018},
  doi     = {10.1103/PhysRevLett.120.040405}
}

@misc{Cao2017,
  author = {Cao, Yudong and Guerreschi, Gian Giacomo and Aspuru-Guzik, Al{\'a}n},
  title  = {{Quantum neuron: an elementary building block for machine learning on quantum computers}},
  year   = {2017},
  url    = {https://arxiv.org/abs/1711.11240},
  note   = {Preprint}
}

@article{Tacchino2019,
  author  = {Tacchino, Francesco and Macchiavello, Chiara and Gerace, Dario and Bajoni, Daniele},
  title   = {{An artificial neuron implemented on an actual quantum processor}},
  journal = {npj Quantum Information},
  volume  = {5},
  pages   = {26},
  year    = {2019},
  doi     = {10.1038/s41534-019-0140-4}
}

@article{Kristensen2021,
  author  = {Kristensen, Lasse Bj{\o}rn and Degroote, Matthias and Wittek, Peter and Aspuru-Guzik, Al{\'a}n and Zinner, Nikolaj T.},
  title   = {{An artificial spiking quantum neuron}},
  journal = {npj Quantum Information},
  volume  = {7},
  pages   = {59},
  year    = {2021},
  doi     = {10.1038/s41534-021-00381-7}
}

@article{GonzalezRaya2019,
  author  = {Gonz{\'a}lez-Raya, Tasio and Cheng, Xiao-Hang and Egusquiza, {\'I}{\~n}igo L. and Chen, Xi and Sanz, Mikel and Solano, Enrique},
  title   = {{Quantized single-ion-channel Hodgkin--Huxley model for quantum neurons}},
  journal = {Physical Review Applied},
  volume  = {12},
  pages   = {014037},
  year    = {2019},
  doi     = {10.1103/PhysRevApplied.12.014037}
}

@article{GonzalezRaya2020,
  author  = {Gonz{\'a}lez-Raya, Tasio and Solano, Enrique and Sanz, Mikel},
  title   = {{Quantized three-ion-channel neuron model for neural action potentials}},
  journal = {Quantum},
  volume  = {4},
  pages   = {224},
  year    = {2020},
  doi     = {10.22331/q-2020-01-20-224},
  note    = {The journal flags a post-publication correction; see the corrected author manuscript at arXiv:1906.07570v3}
}

@article{BrandPetruccione2024,
  author  = {Brand, Dean and Petruccione, Francesco},
  title   = {{A quantum leaky integrate-and-fire spiking neuron and network}},
  journal = {npj Quantum Information},
  volume  = {10},
  pages   = {125},
  year    = {2024},
  doi     = {10.1038/s41534-024-00921-x}
}

@misc{Chen2025SQS,
  author = {Chen, Jiechen and Rajendran, Bipin and Simeone, Osvaldo},
  title  = {{Stochastic quantum spiking neural networks with quantum memory and local learning}},
  year   = {2025},
  url    = {https://arxiv.org/abs/2506.21324},
  note   = {Preprint, version 3 of 14 July 2026}
}

@article{Steinbrecher2019,
  author  = {Steinbrecher, Gregory R. and Olson, Jonathan P. and Englund, Dirk and Carolan, Jacques},
  title   = {{Quantum optical neural networks}},
  journal = {npj Quantum Information},
  volume  = {5},
  pages   = {60},
  year    = {2019},
  doi     = {10.1038/s41534-019-0174-7}
}

@article{Killoran2019,
  author  = {Killoran, Nathan and Bromley, Thomas R. and Arrazola, Juan Miguel and Schuld, Maria and Quesada, Nicol{\'a}s and Lloyd, Seth},
  title   = {{Continuous-variable quantum neural networks}},
  journal = {Physical Review Research},
  volume  = {1},
  pages   = {033063},
  year    = {2019},
  doi     = {10.1103/PhysRevResearch.1.033063}
}

@article{FujiiNakajima2017,
  author  = {Fujii, Keisuke and Nakajima, Kohei},
  title   = {{Harnessing disordered-ensemble quantum dynamics for machine learning}},
  journal = {Physical Review Applied},
  volume  = {8},
  pages   = {024030},
  year    = {2017},
  doi     = {10.1103/PhysRevApplied.8.024030}
}

@article{GarciaBeni2023,
  author  = {Garc{\'\i}a-Beni, Jorge and Giorgi, Gian Luca and Soriano, Miguel C. and Zambrini, Roberta},
  title   = {{Scalable photonic platform for real-time quantum reservoir computing}},
  journal = {Physical Review Applied},
  volume  = {20},
  pages   = {014051},
  year    = {2023},
  doi     = {10.1103/PhysRevApplied.20.014051}
}

@article{Sannia2024,
  author  = {Sannia, Antonio and Mart{\'\i}nez-Pe{\~n}a, Rodrigo and Soriano, Miguel C. and Giorgi, Gian Luca and Zambrini, Roberta},
  title   = {{Dissipation as a resource for Quantum Reservoir Computing}},
  journal = {Quantum},
  volume  = {8},
  pages   = {1291},
  year    = {2024},
  doi     = {10.22331/q-2024-03-20-1291}
}

@article{ChuaKang1976,
  author  = {Chua, Leon O. and Kang, Sung-Mo},
  title   = {{Memristive devices and systems}},
  journal = {Proceedings of the IEEE},
  volume  = {64},
  pages   = {209--223},
  year    = {1976},
  doi     = {10.1109/PROC.1976.10092}
}

@article{Salmilehto2017,
  author  = {Salmilehto, Juha and Deppe, Frank and Massimiliano Di Ventra and Sanz, Mikel and Solano, Enrique},
  title   = {{Quantum memristors with superconducting circuits}},
  journal = {Scientific Reports},
  volume  = {7},
  pages   = {42044},
  year    = {2017},
  doi     = {10.1038/srep42044}
}

@article{DiMicco2025,
  author  = {Simone Di Micco and Polacchi, Beatrice and Giordani, Taira and Sciarrino, Fabio},
  title   = {{Quantum memristor with vacuum-one-photon qubits}},
  journal = {Physical Review Research},
  volume  = {7},
  pages   = {043131},
  year    = {2025},
  doi     = {10.1103/4kpy-xfq2}
}

@article{FerraraLoFranco2025,
  author  = {Ferrara, Alberto and Rosario Lo Franco},
  title   = {{Entanglement and coherence dynamics in photonic quantum memristors}},
  journal = {Physical Review A},
  volume  = {111},
  pages   = {012421},
  year    = {2025},
  doi     = {10.1103/PhysRevA.111.012421}
}

@article{Paparelle2026,
  author  = {Paparelle, Iris and Henaff, Johan and Garc{\'\i}a-Beni, Jorge and Gillet, {\'E}milie and Montesinos, Daniel and Giorgi, Gian Luca and Soriano, Miguel C. and Zambrini, Roberta and Parigi, Valentina},
  title   = {{Experimental memory control in continuous-variable optical quantum reservoir computing}},
  journal = {Nature Photonics},
  volume  = {20},
  pages   = {413--420},
  year    = {2026},
  doi     = {10.1038/s41566-026-01880-9}
}

@article{Cimini2026,
  author  = {Cimini, Valeria and Sohoni, Mandar M. and Presutti, Federico and Malia, Benjamin K. and Ma, Shi-Yuan and Yanagimoto, Ryotatsu and Wang, Tianyu and Onodera, Tatsuhiro and Wright, Logan G. and McMahon, Peter L.},
  title   = {{Large-scale quantum reservoir computing using a Gaussian Boson Sampler}},
  journal = {npj Quantum Information},
  volume  = {12},
  pages   = {104},
  year    = {2026},
  doi     = {10.1038/s41534-026-01251-w}
}

@article{DiBartolo2026,
  author  = {Rosario Di Bartolo and Piacentini, Simone and Ceccarelli, Francesco and Corrielli, Giacomo and Osellame, Roberto and Cimini, Valeria and Sciarrino, Fabio},
  title   = {{Time-series forecasting with multiphoton quantum states and integrated photonics}},
  journal = {npj Quantum Information},
  volume  = {12},
  pages   = {91},
  year    = {2026},
  doi     = {10.1038/s41534-026-01236-9}
}

@article{Nerenberg2025,
  author  = {Nerenberg, Sam and Neill, Oliver D. and Marcucci, Giulia and Faccio, Daniele},
  title   = {{Photon number-resolving quantum reservoir computing}},
  journal = {Optica Quantum},
  volume  = {3},
  pages   = {201--210},
  year    = {2025},
  doi     = {10.1364/OPTICAQ.553294}
}

@misc{Ekici2026,
  author = {Ekici, {\c{C}}a{\u{g}}{\i}n},
  title  = {{A programmable linear optical quantum reservoir with measurement feedback for time series analysis}},
  year   = {2026},
  url    = {https://arxiv.org/abs/2602.17440},
  note   = {Preprint}
}

@article{Kobayashi2024,
  author  = {Kobayashi, Kaito and Fujii, Keisuke and Yamamoto, Naoki},
  title   = {{Feedback-driven quantum reservoir computing for time-series analysis}},
  journal = {PRX Quantum},
  volume  = {5},
  pages   = {040325},
  year    = {2024},
  doi     = {10.1103/PRXQuantum.5.040325}
}

@misc{WangQRC2026,
  author = {Wang, Wei and Tang, Zan and Fang, Menglong and Su, Daiqin and Gu, Mile and Thompson, Jayne and Chin, Lip Ket and Cai, Hong and Kwek, Leong-Chuan and Liu, Ai-Qun},
  title  = {{Versatile quantum machine learning with an ultra-low power photonic quantum reservoir computer}},
  year   = {2026},
  url    = {https://arxiv.org/abs/2609.24381},
  note   = {Preprint, accessed 11~November 2026}
}

@article{Vandoorne2014,
  author  = {Vandoorne, Kristof and Mechet, Pauline and {Van Vaerenbergh}, Thomas and Fiers, Martin and Morthier, Geert and Verstraeten, David and Schrauwen, Benjamin and Dambre, Joni and Bienstman, Peter},
  title   = {{Experimental demonstration of reservoir computing on a silicon photonics chip}},
  journal = {Nature Communications},
  volume  = {5},
  pages   = {3541},
  year    = {2014},
  doi     = {10.1038/ncomms4541}
}

@article{Feldmann2019,
  author  = {Feldmann, Johannes and Youngblood, Nathan and Wright, C. David and Bhaskaran, Harish and Pernice, Wolfram H. P.},
  title   = {{All-optical spiking neurosynaptic networks with self-learning capabilities}},
  journal = {Nature},
  volume  = {569},
  pages   = {208--214},
  year    = {2019},
  doi     = {10.1038/s41586-019-1157-8}
}

@article{Bogaerts2020,
  author  = {Bogaerts, Wim and P{\'e}rez, Daniel and Capmany, Jos{\'e} and Miller, David A. B. and Poon, Joyce and Englund, Dirk and Morichetti, Francesco and Melloni, Andrea},
  title   = {{Programmable photonic circuits}},
  journal = {Nature},
  volume  = {586},
  pages   = {207--216},
  year    = {2020},
  doi     = {10.1038/s41586-020-2764-0}
}

@article{PsiQuantum2025,
  author  = {{PsiQuantum team}},
  title   = {{A manufacturable platform for photonic quantum computing}},
  journal = {Nature},
  volume  = {641},
  pages   = {876--883},
  year    = {2025},
  doi     = {10.1038/s41586-025-08820-7}
}

@article{GiarmatziCosta2021,
  author  = {Giarmatzi, Christina and Costa, Fabio},
  title   = {{Witnessing quantum memory in non-Markovian processes}},
  journal = {Quantum},
  volume  = {5},
  pages   = {440},
  year    = {2021},
  doi     = {10.22331/q-2021-04-26-440}
}

@misc{Nigro2026,
  author = {Nigro, Luca and Monzani, Francesco and Prati, Enrico},
  title  = {{Non-Markovian dissipation as a resource for quantum reservoir computing}},
  year   = {2026},
  url    = {https://arxiv.org/abs/2609.40172},
  note   = {Preprint}
}

@misc{Lim2026,
  author = {Lim, Chaehyeon and Park, Hyungchul and Chae, Beomjoon and Kwak, Jeonghun and Lee, Soo-Yeon and Park, Namkyoo and Yu, Sunkyu},
  title  = {{Scalable memory sharing in photonic quantum memristors for reservoir computing}},
  year   = {2026},
  url    = {https://arxiv.org/abs/2601.23044},
  note   = {Preprint}
}

@article{Dutta2026,
  author  = {Dutta, Jayita and others},
  title   = {{Increased endurance of nonvolatile photonics enabled by nanostructured phase-change materials}},
  journal = {Advanced Materials},
  volume  = {38},
  pages   = {e22895},
  year    = {2026},
  doi     = {10.1002/adma.202522895}
}

@article{Gao2026,
  author  = {Gao, Xu and Cao, Gangrui and Tian, Yushui and Zhang, Yi and Wang, Lei and Tan, Yang and Chen, Feng},
  title   = {{All-optical thin-film lithium niobate memristor}},
  journal = {Nature Photonics},
  year    = {2026},
  doi     = {10.1038/s41566-026-02048-1},
  note    = {Advance online publication, 6 November 2026}
}

@article{Sperling2012,
  author  = {Sperling, Jan and Vogel, Werner and Agarwal, Girish S.},
  title   = {{True photocounting statistics of multiple on-off detectors}},
  journal = {Physical Review A},
  volume  = {85},
  pages   = {023820},
  year    = {2012},
  doi     = {10.1103/PhysRevA.85.023820}
}

@article{GardinerCollett1985,
  author  = {Gardiner, Crispin W. and Collett, Matthew J.},
  title   = {{Input and output in damped quantum systems: Quantum stochastic differential equations and the master equation}},
  journal = {Physical Review A},
  volume  = {31},
  pages   = {3761--3774},
  year    = {1985},
  doi     = {10.1103/PhysRevA.31.3761}
}

@article{Gardiner1993,
  author  = {Gardiner, Crispin W.},
  title   = {{Driving a quantum system with the output field from another driven quantum system}},
  journal = {Physical Review Letters},
  volume  = {70},
  pages   = {2269--2272},
  year    = {1993},
  doi     = {10.1103/PhysRevLett.70.2269}
}

@article{Baragiola2012,
  author  = {Baragiola, Ben Q. and Cook, Robert L. and Bra{\'n}czyk, Agata M. and Combes, Joshua},
  title   = {{$N$-photon wave packets interacting with an arbitrary quantum system}},
  journal = {Physical Review A},
  volume  = {86},
  pages   = {013811},
  year    = {2012},
  doi     = {10.1103/PhysRevA.86.013811}
}

@article{Bose2024,
  author  = {Bose, Debapam and Harrington, Mark W. and Isichenko, Andrei and Liu, Kaikai and Wang, Jiawei and Chauhan, Nitesh and Newman, Zachary L. and Blumenthal, Daniel J.},
  title   = {{Anneal-free ultra-low loss silicon nitride integrated photonics}},
  journal = {Light: Science \& Applications},
  volume  = {13},
  pages   = {156},
  year    = {2024},
  doi     = {10.1038/s41377-024-01503-4}
}

@article{Liu2022,
  author  = {Liu, Kaikai and Jin, Naijun and Cheng, Haotian and Chauhan, Nitesh and Puckett, Matthew W. and Nelson, Karl D. and Behunin, Ryan O. and Rakich, Peter T. and Blumenthal, Daniel J.},
  title   = {{Ultralow 0.034\,dB/m loss wafer-scale integrated photonics realizing 720 million $Q$ and 380\,$\mu$W threshold Brillouin lasing}},
  journal = {Optics Letters},
  volume  = {47},
  pages   = {1855--1858},
  year    = {2022},
  doi     = {10.1364/OL.454392}
}

@article{Thiele2025,
  author  = {Thiele, Frederik and others},
  title   = {{Cryogenic feedforward of a photonic quantum state}},
  journal = {Optica},
  volume  = {12},
  pages   = {720--727},
  year    = {2025},
  doi     = {10.1364/OPTICA.551287}
}

@article{Youngblood2023,
  author  = {Youngblood, Nathan and Carlos A. R{\'\i}os Ocampo and Pernice, Wolfram H. P. and Bhaskaran, Harish},
  title   = {{Integrated optical memristors}},
  journal = {Nature Photonics},
  volume  = {17},
  pages   = {561--572},
  year    = {2023},
  doi     = {10.1038/s41566-023-01217-w}
}

@techreport{VanWagner1987,
  author      = {{Van Wagner}, Charles E.},
  title       = {{Development and structure of the Canadian Forest Fire Weather Index System}},
  type        = {Forestry Technical Report},
  number      = {35},
  institution = {Canadian Forestry Service},
  address     = {Ottawa},
  year        = {1987},
  url         = {https://ostrnrcan-dostrncan.canada.ca/items/d96e56aa-e836-4394-ba29-3afe91c3aa6c},
  note        = {ISBN 0-662-15198-4 (equivalent ISBN-13: 978-0-662-15198-2)}
}

@article{Bartlett2002,
  author  = {Bartlett, Stephen D. and Sanders, Barry C. and Braunstein, Samuel L. and Nemoto, Kae},
  title   = {{Efficient classical simulation of continuous variable quantum information processes}},
  journal = {Physical Review Letters},
  volume  = {88},
  pages   = {097904},
  year    = {2002},
  doi     = {10.1103/PhysRevLett.88.097904}
}

@article{Dambre2012,
  author  = {Dambre, Joni and Verstraeten, David and Schrauwen, Benjamin and Massar, Serge},
  title   = {{Information processing capacity of dynamical systems}},
  journal = {Scientific Reports},
  volume  = {2},
  pages   = {514},
  year    = {2012},
  doi     = {10.1038/srep00514}
}

@article{Appeltant2011,
  author  = {Appeltant, Lennert and Soriano, Miguel C. and {Van der Sande}, Guy and Danckaert, Jan and Massar, Serge and Dambre, Joni and Schrauwen, Benjamin and Mirasso, Claudio R. and Fischer, Ingo},
  title   = {{Information processing using a single dynamical node as complex system}},
  journal = {Nature Communications},
  volume  = {2},
  pages   = {468},
  year    = {2011},
  doi     = {10.1038/ncomms1476}
}

@article{Mujal2023,
  author  = {Mujal, Pere and Mart{\'\i}nez-Pe{\~n}a, Rodrigo and Giorgi, Gian Luca and Soriano, Miguel C. and Zambrini, Roberta},
  title   = {{Time-series quantum reservoir computing with weak and projective measurements}},
  journal = {npj Quantum Information},
  volume  = {9},
  pages   = {16},
  year    = {2023},
  doi     = {10.1038/s41534-023-00682-z}
}

@article{Wright2022,
  author  = {Wright, Logan G. and Onodera, Tatsuhiro and Stein, Martin M. and Wang, Tianyu and Schachter, Darren T. and Hu, Zoey and McMahon, Peter L.},
  title   = {{Deep physical neural networks trained with backpropagation}},
  journal = {Nature},
  volume  = {601},
  pages   = {549--555},
  year    = {2022},
  doi     = {10.1038/s41586-021-04223-6}
}

@article{Chiribella2009,
  author  = {Chiribella, Giulio and D'Ariano, Giacomo Mauro and Perinotti, Paolo},
  title   = {{Theoretical framework for quantum networks}},
  journal = {Physical Review A},
  volume  = {80},
  pages   = {022339},
  year    = {2009},
  doi     = {10.1103/PhysRevA.80.022339}
}

@article{Korzh2020,
  author  = {Korzh, Boris and others},
  title   = {{Demonstration of sub-3 ps temporal resolution with a superconducting nanowire single-photon detector}},
  journal = {Nature Photonics},
  volume  = {14},
  pages   = {250--255},
  year    = {2020},
  doi     = {10.1038/s41566-020-0589-x}
}

@article{Kovtoniuk2026,
  author  = {Kovtoniuk, V. S. and Bohmann, M. and Semenov, A. A.},
  title   = {{Nonclassical photocounting statistics with a single on-off detector}},
  journal = {Physical Review A},
  volume  = {113},
  pages   = {063726},
  year    = {2026},
  doi     = {10.1103/pknl-24xd}
}

@misc{FIRMS2026,
  author = {{NASA}},
  title  = {{FIRMS: Fire Information for Resource Management System}},
  year   = {2026},
  url    = {https://firms.modaps.eosdis.nasa.gov/},
  note   = {Official data-access and product documentation, accessed 10 November 2026. NOAA stopped sending Suomi NPP data to users at 15:40 UTC on 2 November 2026; this is the time in Update \#4 of its notice, and earlier notices gave 13:00 UTC, \url{https://www.ospo.noaa.gov/data/messages/2026/11/MSG_20261102_1800.html}. NASA states that historical data stay available, \url{https://www.earthdata.nasa.gov/news/blog/transitioning-from-suomi-npp-viirs-omps-what-firms-users-need-know}}
}

@article{MunozSabater2021,
  author  = {Mu{\~n}oz-Sabater, Joaqu{\'\i}n and others},
  title   = {{ERA5-Land: a state-of-the-art global reanalysis dataset for land applications}},
  journal = {Earth System Science Data},
  volume  = {13},
  pages   = {4349--4383},
  year    = {2021},
  doi     = {10.5194/essd-13-4349-2021}
}

@misc{Schroeder2025,
  author       = {Schroeder, Wilfrid and Giglio, Louis and Hall, Joanne},
  title        = {{Collection 2 Visible Infrared Imaging Radiometer Suite (VIIRS) 375-m active fire product user's guide, version 1.2}},
  howpublished = {NOAA/NESDIS and University of Maryland; hosted by NASA Earthdata},
  month        = jun,
  year         = {2025},
  url          = {https://www.earthdata.nasa.gov/s3fs-public/2025-06/VIIRS_C2_AF-375m_User_Guide_1.2.pdf}
}

@inproceedings{ChenGuestrin2016,
  author    = {Chen, Tianqi and Guestrin, Carlos},
  title     = {{XGBoost: A scalable tree boosting system}},
  booktitle = {Proceedings of the 22nd ACM SIGKDD International Conference on Knowledge Discovery and Data Mining},
  pages     = {785--794},
  year      = {2016},
  doi       = {10.1145/2939672.2939785}
}

@article{DaviesLoihi2018,
  author  = {Davies, Mike and others},
  title   = {{Loihi: A neuromorphic manycore processor with on-chip learning}},
  journal = {IEEE Micro},
  volume  = {38},
  pages   = {82--99},
  year    = {2018},
  doi     = {10.1109/MM.2018.112130359}
}

@article{Yin2025,
  author  = {Yin, Zhenghao and others},
  title   = {{Experimental quantum-enhanced kernel-based machine learning on a photonic processor}},
  journal = {Nature Photonics},
  volume  = {19},
  pages   = {1020--1027},
  year    = {2025},
  doi     = {10.1038/s41566-025-01682-5}
}

@misc{Bai2018,
  author = {Bai, Shaojie and Kolter, J. Zico and Koltun, Vladlen},
  title  = {{An empirical evaluation of generic convolutional and recurrent networks for sequence modeling}},
  year   = {2018},
  url    = {https://arxiv.org/abs/1803.01271},
  note   = {Preprint}
}

@article{Delaney2021,
  author  = {Delaney, Matthew and Zeimpekis, Ioannis and Du, Han and Yan, Xingzhao and Banakar, Mehdi and Thomson, David J. and Hewak, Daniel W. and Muskens, Otto L.},
  title   = {{Nonvolatile programmable silicon photonics using an ultralow-loss Sb$_2$Se$_3$ phase change material}},
  journal = {Science Advances},
  volume  = {7},
  pages   = {eabg3500},
  year    = {2021},
  doi     = {10.1126/sciadv.abg3500}
}

@article{Pernice2012,
  author  = {Pernice, Wolfram H. P. and Schuck, Carsten and Minaeva, Olga and Li, Mo and Goltsman, Gregory N. and Sergienko, Alexander V. and Tang, Hong X.},
  title   = {{High-speed and high-efficiency travelling wave single-photon detectors embedded in nanophotonic circuits}},
  journal = {Nature Communications},
  volume  = {3},
  pages   = {1325},
  year    = {2012},
  doi     = {10.1038/ncomms2307}
}

@article{Clements2016,
  author  = {Clements, William R. and Humphreys, Peter C. and Metcalf, Benjamin J. and Kolthammer, W. Steven and Walmsley, Ian A.},
  title   = {{Optimal design for universal multiport interferometers}},
  journal = {Optica},
  volume  = {3},
  pages   = {1460--1465},
  year    = {2016},
  doi     = {10.1364/OPTICA.3.001460}
}

@article{Tischler2018,
  author  = {Tischler, Nora and Rockstuhl, Carsten and S{\l}owik, Karolina},
  title   = {{Quantum optical realization of arbitrary linear transformations allowing for loss and gain}},
  journal = {Physical Review X},
  volume  = {8},
  pages   = {021017},
  year    = {2018},
  doi     = {10.1103/PhysRevX.8.021017}
}

@article{Taballione2023,
  author  = {Taballione, Caterina and others},
  title   = {{20-mode universal quantum photonic processor}},
  journal = {Quantum},
  volume  = {7},
  pages   = {1071},
  year    = {2023},
  doi     = {10.22331/q-2023-08-01-1071}
}

@article{WangEntropy2026,
  author  = {Wang, Jiachao and Mao, Wentao and Yang, Tengze and Zhang, Qiming and Li, Wei},
  title   = {{Evaluating photonic quantum memristors in noisy environments}},
  journal = {Entropy},
  volume  = {28},
  pages   = {507},
  year    = {2026},
  doi     = {10.3390/e28050507}
}

@article{WangLN2018,
  author  = {Wang, Cheng and Zhang, Mian and Chen, Xi and Bertrand, Maxime and Shams-Ansari, Amirhassan and Chandrasekhar, Sethumadhavan and Winzer, Peter and Lon{\v{c}}ar, Marko},
  title   = {{Integrated lithium niobate electro-optic modulators operating at CMOS-compatible voltages}},
  journal = {Nature},
  volume  = {562},
  pages   = {101--104},
  year    = {2018},
  doi     = {10.1038/s41586-018-0551-y}
}

@article{Eltes2020,
  author  = {Eltes, Felix and others},
  title   = {{An integrated optical modulator operating at cryogenic temperatures}},
  journal = {Nature Materials},
  volume  = {19},
  pages   = {1164--1168},
  year    = {2020},
  doi     = {10.1038/s41563-020-0725-5}
}

@article{Govdeli2024,
  author  = {Govdeli, Alperen and Straguzzi, John N. and Yong, Zheng and Lin, Yiding and Luo, Xianshu and Chua, Hongyao and Lo, Guo-Qiang and Sacher, Wesley D. and Poon, Joyce K. S.},
  title   = {{Room-temperature waveguide-coupled silicon single-photon avalanche diodes}},
  journal = {npj Nanophotonics},
  volume  = {1},
  pages   = {2},
  year    = {2024},
  doi     = {10.1038/s44310-024-00003-y}
}

@article{Wan2020,
  author  = {Wan, Noel H. and others},
  title   = {{Large-scale integration of artificial atoms in hybrid photonic circuits}},
  journal = {Nature},
  volume  = {583},
  pages   = {226--231},
  year    = {2020},
  doi     = {10.1038/s41586-020-2441-3}
}

@article{Elshaari2020,
  author  = {Elshaari, Ali W. and Pernice, Wolfram and Srinivasan, Kartik and Benson, Oliver and Zwiller, Val},
  title   = {{Hybrid integrated quantum photonic circuits}},
  journal = {Nature Photonics},
  volume  = {14},
  pages   = {285--298},
  year    = {2020},
  doi     = {10.1038/s41566-020-0609-x},
  note    = {Article updated following Author Correction, doi:10.1038/s41566-020-0639-4}
}

@article{XuSelfcal2022,
  author  = {Xu, Xingyuan and Ren, Guanghui and Feleppa, Tim and Liu, Xumeng and Boes, Andreas and Mitchell, Arnan and Lowery, Arthur J.},
  title   = {{Self-calibrating programmable photonic integrated circuits}},
  journal = {Nature Photonics},
  volume  = {16},
  pages   = {595--602},
  year    = {2022},
  doi     = {10.1038/s41566-022-01020-z}
}

@article{Heine2026,
  author  = {Heine, Jan and {Dur{\'a}n G{\'o}mez}, Juan Samuel Sebasti{\'a}n and Kues, Michael},
  title   = {{Tunable coupler--augmented microrings: Reconfigurable Q-factor control for foundry-scale quantum light sources}},
  journal = {Nanophotonics},
  volume  = {15},
  pages   = {e70043},
  year    = {2026},
  doi     = {10.1002/nap2.70043}
}

@article{Fiurasek2024,
  author  = {Fiur{\'a}{\v{s}}ek, Jarom{\'i}r},
  title   = {{Tight nonclassicality criteria for unbalanced Hanbury Brown--Twiss measurement scheme with click detectors}},
  journal = {Physical Review A},
  volume  = {109},
  pages   = {033713},
  year    = {2024},
  doi     = {10.1103/PhysRevA.109.033713}
}

@misc{Bartkiewicz2026,
  author = {Bartkiewicz, Karol and Tulewicz, Patrycja and Miranowicz, Adam},
  title  = {{Memory-kernel dynamics of a photonic memristor and steering in its coherent extension}},
  year   = {2026},
  url    = {https://arxiv.org/abs/2611.41571},
  note   = {Preprint}
}

@article{Tang2023,
  author  = {Tang, Jia-Liang and {Alvarado Barrios}, Gabriel and Solano, Enrique and Albarr{\'a}n-Arriagada, Francisco},
  title   = {{Tunable non-Markovianity for bosonic quantum memristors}},
  journal = {Entropy},
  volume  = {25},
  pages   = {756},
  year    = {2023},
  doi     = {10.3390/e25050756}
}

@misc{Jiang2026,
  author = {Jiang, Hong and Wu, Yu and Ban, Yue and Chen, Xi and Garc{\'i}a-Ripoll, Juan Jos{\'e}},
  title  = {{Programmable coherent memory kernels for quantum reservoir computing in waveguide QED}},
  year   = {2026},
  url    = {https://arxiv.org/abs/2609.27072},
  note   = {Preprint}
}

@misc{Tariq2026,
  author = {Tariq, Shehbaz and Talha, Muhammad and Ali, Arshid and Diyan, Muhammad and Chatzinotas, Symeon},
  title  = {{Quantum reservoir computing: Recent advances and future directions}},
  year   = {2026},
  url    = {https://arxiv.org/abs/2607.18552},
  note   = {Preprint}
}

\end{document}